# Enabling Photon Minibeam Radiation Therapy on a Modern Clinical Linear Accelerator: Technical Development and Dosimetric Characterization

**Xingyu Lu**[1]**, Wenqiang Gu**[1]**, Kai Jiang**[1]**, Lixiang Guo**[1]**, Fardous Reaz**[1]**, Andrew Godley**[1]**, Yang Kyun Park**[1]**, Ken Kang-Hsin Wang**[1]**, Hao Gao**[1]**, Yuting Lin**[1]

[1]Department of Radiation Oncology, University of Texas Southwestern Medical Center, Dallas 75235, USA

## Abstract

**Objective:** Enabling photon minibeam radiation therapy (MBRT) on modern clinical linear accelerators offers an opportunity to leverage established radiotherapy technologies and facilitate its clinical translation. This study aimed to develop and dosimetrically characterize a photon MBRT delivery system based on an accessory tray-mounted multi-slit collimator, designed to minimize hardware modification and setup complexity on a clinical Elekta Versa C-arm linear accelerator.

**Approach:** The collimator contained 17 parallel slits, each 2 mm wide with 6 mm center-to-center spacing. EBT-XD film was the primary high-resolution dosimeter; EBT4 provided an independent low-dose comparison, and Sphinx Compact and MyQA SRS provided detector-array comparisons. Central-axis percentage depth dose (PDD) was evaluated for $2 \times 2$ to $20 \times 20$ $cm^2$ fields and two orthogonal MSC-mount orientations. Planar profiles evaluated 6 MV and 6 FFF beams, $4 \times 4$ and $10 \times 10$ $cm^2$ fields, depths of 2, 5, and 10 cm, air gaps of 50–300 mm, and multiple collimator-angle combinations.

**Main results:** Under the reference 6 MV, $10 \times 10$ $cm^2$, 243-mm air-gap condition, 11 central peaks were resolved. Mean center-to-center spacing increased from 9.35 mm at D2 to 10.09 mm at D10, and mean FWHM increased from 4.28 to 5.20 mm. $PVDR_{avg}$ decreased from 4.051 at D2 to 3.608 at D5 and 3.058 at D10, reflecting beamlet broadening and an increased relative valley-dose contribution with depth. Differences in normalized PDD between mount orientations did not exceed 2.18 percentage points. Under same geometric conditions, 6 FFF yielded higher $PVDR_{avg}$ than 6 MV and was associated with lower mean valley dose. Increasing air gap enlarged projected beamlet spacing and FWHM and increased $PVDR_{avg}$. Inverse-square normalization substantially reduced air-gap-associated variation in mean peak dose, while residual valley-dose differences remained. Collimator rotation generated distinct multidirectional lattice-like composite patterns.

**Significance:** The accessory tray-mounted multi-slit collimator provides a practical approach to enabling photon MBRT on a modern clinical linear accelerator with minimal hardware modification and setup complexity. The design accommodates future integration with existing machine safety mechanisms while preserving conventional linac delivery flexibility. Together with comprehensive dosimetric characterization, this development establishes an initial technical foundation for leveraging advanced clinical radiotherapy capabilities and facilitating the clinical translation of photon MBRT.

# 1 Introduction

Unlike conventional external-beam radiotherapy, which generally aims to deliver a spatially uniform **dose** to the target, spatially fractionated radiation therapy (SFRT) intentionally creates dose heterogeneity through alternating high-dose peaks and low-dose valleys, with the potential to improve the therapeutic ratio (Li et al., 2024; Prezado et al., 2024). Minibeam radiation therapy (MBRT) is a form of SFRT that implements this concept using millimeter-scale beamlets to create narrow peak and valley dose regions. The key dosimetric parameters are beam width, center-to-center spacing, peak and valley doses, and peak-to-valley dose ratio (PVDR) (McGarrigle et al., 2024; Prezado et al., 2024). Preclinical studies, particularly those using proton MBRT, have demonstrated substantial normal-tissue sparing while maintaining or improving tumor control, highlighting the therapeutic potential of this approach in brain tumor models. (Prezado et al., 2019, 2018, 2017). Although the underlying biological mechanisms remain partially understood, emerging evidence suggests that spatial dose heterogeneity and immune-mediated responses may contribute to the observed therapeutic benefits (Iturri et al., 2025; Potiron et al., 2024). These promising findings have motivated increasing interest in the development of clinically accessible MBRT delivery technologies.

The feasibility of generating photon minibeams using medical linear accelerators has been demonstrated with limited data in previous studies (Cranmer-Sargison et al., 2015; Kundapur et al., 2022). Furthermore, a randomized veterinary study of linac-generated photon minibeams in dogs with de novo brain tumors reported promising tumor response and preservation of normal brain structures, providing encouraging evidence for clinical translation evidence (Kundapur et al., 2022). Beyond their widespread availability, modern clinical linear accelerators represent technologically mature radiotherapy platforms equipped with advanced capabilities in image guidance, precision patient positioning, sophisticated treatment delivery, and, increasingly, adaptive radiotherapy. Enabling photon MBRT on modern c-arm linear accelerators would allow future applications to leverage the substantial technological advances already established in clinical radiation oncology. Therefore, rather than developing dedicated irradiation platforms, integrating photon MBRT into existing modern clinical linear accelerators offers a promising and practical pathway toward clinical translation.

An essential step toward the clinical translation of photon MBRT is to establish a technically feasible delivery system that can be readily incorporated into existing clinical radiotherapy infrastructure. From a clinical implementation perspective, the hardware should require minimal modification to the treatment unit, allow straightforward and reproducible installation and removal, accommodate existing machine safety mechanisms, and preserve the delivery flexibility of the clinical linear accelerator. Equally important is a comprehensive understanding of the physical and dosimetric characteristics of the resulting minibeam distributions. Previous studies have demonstrated that beamlet geometry and spatial dose modulation depend on collimator design and material, photon beam characteristics, beam divergence, collimator-to-phantom distance, and irradiation depth (Carver et al., 2024; Cranmer-Sargison et al., 2015; McGarrigle et al., 2024; Stengl et al., 2023). These factors influence not only beamlet width, center-to-center spacing, and peak dose but also the valley dose, which is particularly important in determining the peak-to-valley dose ratio (PVDR) and may have significant biological implications (McGarrigle et al., 2024; Sotiropoulos et al., 2025). Accurate characterization of these parameters requires high-spatial-resolution dosimetry capable of resolving steep dose gradients and quantifying low-dose valley regions. Therefore, practical hardware integration and systematic dosimetric characterization are complementary requirements for establishing the technical foundation for clinical photon MBRT.

In this study, we developed a photon MBRT delivery system based on a 10-cm-thick brass multi-slit collimator designed to interface directly with the existing accessory tray of a modern clinical Elekta Versa C-arm linear accelerator. The design prioritizes ease of installation and removal, minimal modification to the treatment unit, compatibility with existing clinical workflows, and provision for integration with machine safety mechanisms through accessory identification coding. Given the importance of accurate dosimetry in minibeam collimator development and commissioning (Carver et al., 2024; Hara et al., 2026), comprehensive dosimetric characterization was performed using EBT-XD film as the primary high-spatial-resolution dosimeter (Miura et al., 2016; Niroomand-Rad et al., 1998; Palmer et al., 2015; Sotiropoulos et al., 2025), supplemented by independent EBT4 film comparisons and detector-array measurements. The physical and dosimetric characteristics of the resulting minibeams, including central-axis percentage depth dose (PDD), beamlet width, center-to-center spacing, peak and valley doses, and PVDR, were systematically investigated as functions of irradiation depth, photon beam configuration, field size, and collimator-to-phantom distance. Furthermore, the feasibility of generating multidirectional, lattice-like dose distributions through conventional linac collimator rotation was investigated to demonstrate the delivery flexibility of the proposed system. By combining practical hardware integration with comprehensive dosimetric characterization, this work establishes an initial technical foundation for enabling photon MBRT on modern clinical linear accelerators and facilitating its future clinical translation.

# 2 Methods

## 2.1 Photon Minibeam Collimator Design and Clinical Integration

A custom photon minibeam multi-slit collimator (MSC) was manufactured by .decimal, LLC (Sanford, FL, USA) for use with a clinical Elekta Versa C-arm linear accelerator. The collimator assembly was designed to interface directly with the existing linac accessory tray, allowing straightforward installation and removal without modification to the treatment unit. Accessory identification coding is planned for integration with the existing machine safety mechanisms.

The 10-cm-thick brass MSC provided a nominal transverse coverage of $10 \times 10$ $cm^2$ and contained 17 slits with a width of 2 mm and a center-to-center (CTC) spacing of 6 mm at the entrance plane. The slit orientations followed the photon beam divergence, while the individual brass plates were not wedged. Geometric projection from the collimator entrance plane yielded a theoretical slit width of 3.04 mm and CTC spacing of 9.13 mm at isocenter.

When mounted on the accessory tray, the MSC entrance and exit surfaces were positioned 343 mm and 243 mm upstream of isocenter, respectively. The air gap was defined as the distance between the MSC exit and the phantom surface, with a reference air gap of 243 mm when the phantom surface was positioned at isocenter. The custom mount accommodated two orthogonal MSC orientations separated by 90° (Figure 1A). The accessory tray-mounted design also allowed the MSC to rotate with the linac collimator, enabling multidirectional irradiation without additional hardware setup.

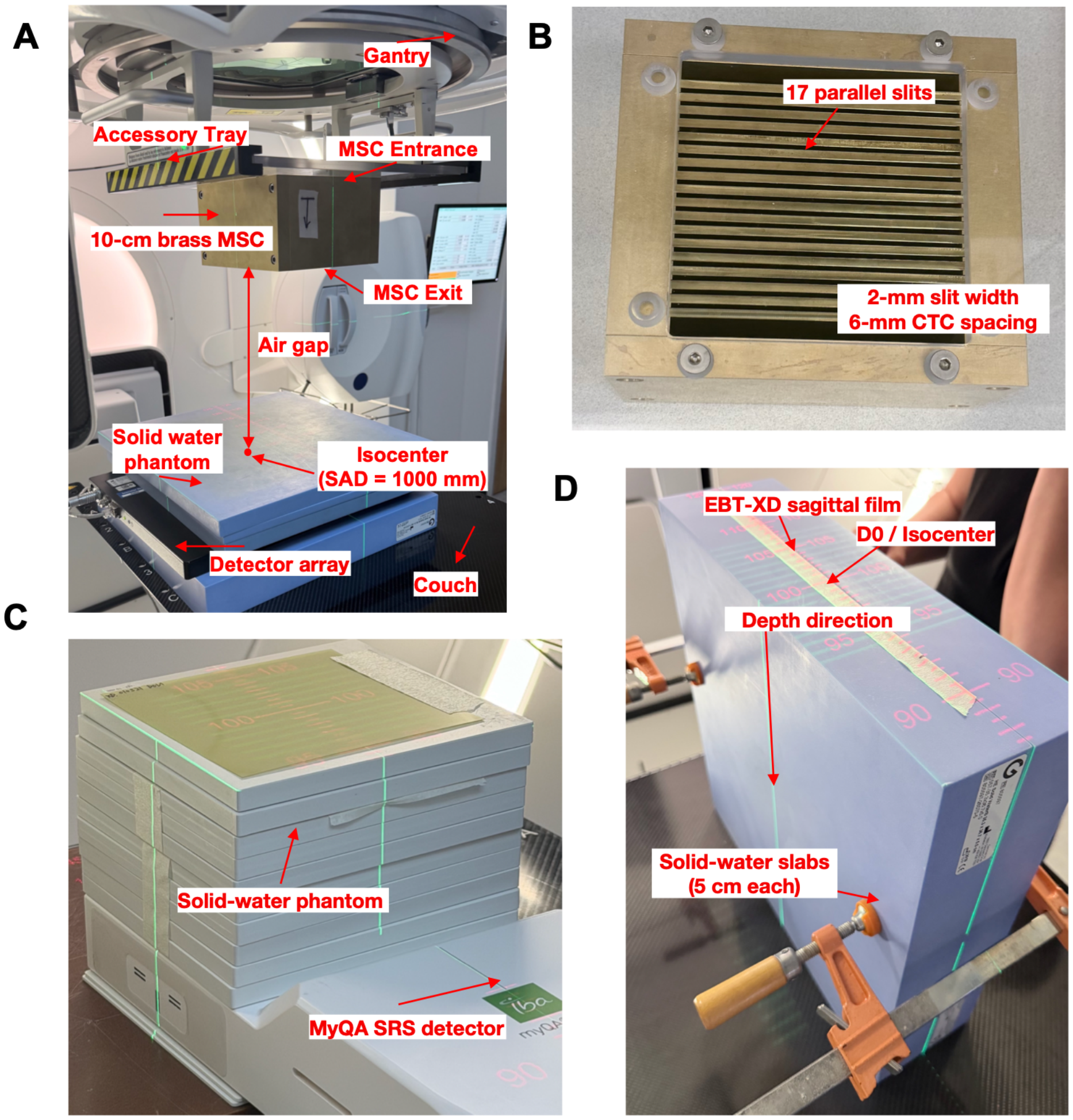

**Figure 1. Photon minibeam collimator design, clinical linac integration, and dosimetric measurement configurations.** (A) Multi-slit collimator (MSC) assembly mounted directly onto the existing accessory tray of the Elekta Versa C-arm linear accelerator, showing the collimator entrance and exit planes, air gap, isocenter, and Sphinx Compact measurement setup. (B) The 10-cm-thick brass MSC containing 17 slits with a nominal slit width of 2 mm and center-to-center spacing of 6 mm. (C) MyQA SRS detector-array setup for complementary dosimetric measurements. (D) Sagittal EBT-XD film positioned between solid-water slabs for central-axis percentage depth dose (PDD) measurements.

## 2.2 Dosimetry systems and radiochromic film processing

### 2.2.1 Radiochromic film dosimetry and processing

Two types of radiochromic film, EBT-XD and EBT4, were used in this study. EBT-XD served as the primary dosimeter because of its high spatial resolution and suitability for high-dose measurements, enabling accurate characterization of narrow beamlets and steep peak-to-valley dose gradients (Miura et al., 2016; Niroomand-Rad et al., 1998; Palmer et al., 2015; Sotiropoulos et al., 2025). EBT-XD was used to acquire two-dimensional dose distributions and quantify lateral dose profiles, beamlet width, CTC spacing, peak and valley doses, PVDR, sagittal-film PDD, and lattice-like composite dose distributions. EBT4 film provided an independent low-dose comparison, particularly in the valley regions, where small absolute dose uncertainties can substantially affect PVDR quantification (McGarrigle et al., 2024; Sotiropoulos et al., 2025; Lombardi et al., 2026; Palmer et al., 2023).

EBT-XD film was calibrated over a dose range of 0–35 Gy (Miura et al., 2016; Palmer et al., 2015). Films were scanned before irradiation and 24 h after irradiation using an Epson Expression 12000XL flatbed scanner. Images were acquired in 48-bit RGB mode at 300 dpi, corresponding to a nominal pixel size of approximately 0.085 mm. The red channel was used for dose conversion (Miura et al., 2016; Niroomand-Rad et al., 1998).

Pre- and post-irradiation film images were registered in MATLAB, and red-channel net optical density (NetOD) was calculated using established radiochromic film dosimetry procedures (Miura et al., 2016; Niroomand-Rad et al., 1998). A calibration curve relating the region-of-interest-averaged NetOD to absorbed dose was applied pixelwise to generate two-dimensional dose maps. The same registration and dose-conversion procedures were applied to calibration and measurement films.

The EBT-XD calibration fit yielded a root-mean-square error (RMSE) of 8.16 cGy ($R^2 = 0.99992$). The independent EBT4 comparison yielded a mean absolute dose difference of 3.95 cGy, an RMS difference of 4.75 cGy, and a maximum absolute difference of 8.36 cGy. The calibration curves, low-dose EBT-XD/EBT4 comparison, and calibration fit residuals are presented in Supplementary Figure S1A–C.

### 2.2.2 Two-Dimensional Detector Arrays

Two detector-array systems, Sphinx Compact and MyQA SRS, were used for open-field verification and complementary minibeam measurements. Measurements acquired under matched irradiation conditions were compared with radiochromic film to assess dose and lateral profile agreement. Given the finite detector sampling pitch and sensitive volume, detector-array measurements may be subject to spatial averaging in regions with steep peak-to-valley dose gradients (Angelou et al., 2024; Kawata et al., 2023). Therefore, radiochromic film remained the primary dosimeter for quantitative characterization of peak and valley doses, beamlet geometry, and PVDR. Table 1 summarizes the dosimetry systems and their respective roles in this study.

**Table 1 Dosimetry systems used in this study.**

| System | Role in this study | Quantitative use |
| --- | --- | --- |
| EBT-XD | Primary high spatial resolution dosimeter | Two-dimensional dose distributions, PDD, beamlet geometry, peak and valley doses, PVDR, and lattice-like composite distributions |
| EBT4 | Independent low-dose comparison | Verification of EBT-XD dose measurements, particularly in valley regions |
| Sphinx Compact | Complementary detector-array measurements | Open-field verification, dose and lateral profile agreement, and minibeam spatial modulation |
| MyQA SRS | Complementary detector-array measurements | Open-field verification, dose and lateral profile agreement, and minibeam spatial modulation |

## 2.3 Irradiation and measurement protocols

A series of measurements was performed to characterize the dosimetric properties and delivery flexibility of the photon MBRT system, including open-field verification, central-axis PDD, depth-dependent minibeam profiles, photon beam configuration and field-size dependence, air-gap effects, and multidirectional composite irradiation. The irradiation and measurement conditions for each experimental series are summarized in Table 2.

### 2.3.1 Minibeam lateral profile measurements with film

Planar film measurements were performed at depths of 2, 5, and 10 cm in solid water, denoted D2, D5, and D10, respectively. Films were positioned between solid-water slabs perpendicular to the beam central axis. Lateral dose profiles were extracted perpendicular to the slit direction from the calibrated two-dimensional dose distributions to quantify beamlet width, CTC spacing, peak and valley doses, and PVDR.

### 2.3.2 Open-field reference measurements

Open-field reference measurements were performed without the MSC to establish baseline dosimetric agreement among the four dosimetry systems. Measurements were acquired using a 6 MV photon beam and a $4 \times 4$ $cm^2$ jaw-defined field. Lateral dose profiles along the Y direction were obtained at D5 and D10 using EBT-XD, EBT4, Sphinx Compact, and MyQA SRS. Film and detector-array measurements were delivered with 600 and 400 MU, respectively. Detector-array doses were scaled by a factor of 1.5, assuming linear dose scaling with MU, for direct comparison with film measurements. All profiles were aligned to the beam central axis before quantitative analysis.

**Table 2 Summary of irradiation and measurement conditions for photon minibeam dosimetric characterization.**

| Measurement | Photon-beam configuration | Field size ($cm^2$) | MSC/linac collimator configuration | Air gap (mm) | Measurement depths | MU | Dosimetry system |
|---|---|---|---|---|---|---|---|
| Open-field reference | 6 MV | 4 × 4 | No MSC | N/A | 5 and 10 cm | 600 film; 400 detector arrays | EBT-XD, EBT4, Sphinx Compact, MyQA SRS |
| Central-axis PDD | 6 MV | 2 × 2<br>4 × 4<br>8 × 8<br>10 × 10<br>15 × 15<br>20 × 20 | MSC 0° and 90°; linac collimator fixed | 243 | Continuous Depth | 3000 | EBT-XD |
| Depth-dependent minibeam profiles | 6 MV<br>6 FFF | 4 × 4<br>10 × 10 | MSC 0° | 243 | 2, 5, and 10 cm | 2000, EBT-XD; 1000, EBT4 | EBT-XD, EBT4, Sphinx Compact, MyQA SRS |
| Air-gap dependence | 6 MV | 10 × 10 | MSC 0° | 50, 100, 200, 300 | 2, 5, and 10 cm | 2000 | EBT-XD |
| Lattice composite irradiation | 6 MV | 4 × 4 | MSC 0°; LC30, LC60, LC90, LC30/60 | 243 | 2, 5, and 10 cm | 1000 per component angle | EBT-XD |

MSC denotes the multi-slit collimator. LC30, LC60, and LC90 denote sequential irradiation at linac collimator angles of 0° and 30°, 60°, or 90°, respectively. LC30/60 denotes sequential irradiation at 0°, 30°, and 60°.

### 2.3.3 Central-Axis PDD Measurements

Central-axis PDD measurements were performed using a 6 MV photon beam with nominal jaw-defined field sizes of 2 × 2, 4 × 4, 8 × 8, 10 × 10, 15 × 15, and 20 × 20 $cm^2$. The primary PDD measurements were acquired with the MSC in the 0° orientation, with the comparison between the 0° and 90° orientations described in Section 2.3.6.

An EBT-XD film was positioned in the sagittal plane containing the beam central axis and sandwiched between two 5-cm-thick solid-water slabs. The phantom surface was positioned at isocenter, and the film was aligned to the center of the jaw-defined field. Following alignment, a gantry offset of 0.5° was applied to minimize potential edge-on film irradiation artifacts. The measurement setup is illustrated in Figure 1D.

Each irradiation was delivered with 3000 MU, with two repeat measurements acquired for each field size and MSC orientation. Central-axis depth-dose profiles were extracted from the calibrated two-dimensional film dose maps along the projected beam central-axis direction and normalized to their respective maximum doses. The reported PDD represents the depth-dose characteristics at the sampled central-axis position within the minibeam pattern. Lateral dose profiles were also extracted from the sagittal-film dose maps at selected depths.

### 2.3.4 Depth-dependent minibeam profiles: Effects of Photon-Beam Configuration and Field Size

Lateral dose profiles were measured to investigate the effects of photon beam configuration, field size, and irradiation depth on minibeam dose distributions. Measurements were performed using 6 MV flattened (6 MV) and flattening filter-free (6 FFF) photon beams with nominal jaw-defined field sizes of 4 × 4 and 10 × 10 $cm^2$. The MSC was maintained in the 0° mount orientation with the reference air gap of 243 mm.

EBT-XD film measurements were acquired at D2, D5, and D10 using 2000 MU. Selected EBT4 measurements were performed using 1000 MU for independent low-dose comparisons, particularly in the valley regions. The calibrated EBT4 dose profiles were scaled by a factor of two for comparison with EBT-XD measurements, assuming linear dose scaling with MU. Complementary measurements were performed using Sphinx Compact and MyQA SRS under matched irradiation conditions to assess agreement between detector-array and film-derived dose profiles.

### 2.3.5 Air-gap impact

The effect of air gap on minibeam geometry and dosimetric characteristics was investigated by adjusting the couch height to vary the distance between the MSC exit surface and the phantom surface. Four air gaps of 50, 100, 200, and 300 mm were evaluated.

Measurements were performed using a 6 MV photon beam, a nominal jaw-defined field size of 10 × 10 $cm^2$, and the MSC in the 0° mount orientation. For each air-gap setting, EBT-XD film measurements were acquired at D2, D5, and D10 using 2000 MU, with identical irradiation and film-processing procedures apart from the air-gap variation.

### 2.3.6 PDD Comparison Between Orthogonal MSC Orientations

To investigate the dependence of central-axis depth-dose characteristics on MSC mounting orientation, sagittal-film PDD measurements were compared between the 0° and 90° MSC orientations while maintaining a fixed linac collimator angle. Measurements followed the protocol described in Section 2.3.3, using a 6 MV photon beam, a 243-mm air gap, and nominal jaw-defined field sizes ranging from $2 \times 2$ to $20 \times 20$ $cm^2$. Each irradiation was delivered with 3000 MU, and the resulting PDD curves were normalized to their respective maximum doses before comparison.

### 2.3.7 Lattice Composite Film Measurements via Collimator Rotation

An important feature of the accessory tray-mounted MSC is its compatibility with existing linac delivery capabilities, allowing flexible spatial dose modulation without additional hardware manipulation. To demonstrate this capability, multidirectional minibeam irradiations were performed using conventional linac collimator rotation. The MSC remained fixed in the 0° mount orientation and rotated with the linac collimator, enabling different lattice-like composite dose distributions to be generated using the same hardware and measurement setup. Measurements were performed using a 6 MV photon beam, a nominal jaw-defined field size of $4 \times 4$ $cm^2$, and a reference air gap of 243 mm.

Four angular configurations were evaluated: LC30 (0° + 30°), LC60 (0° + 60°), LC90 (0° + 90°), and LC30/60 (0° + 30° + 60°). For each configuration, the component fields were delivered sequentially to the same EBT-XD film using 1000 MU per angle. Composite dose distributions were measured at D2, D5, and D10 to characterize the achievable spatial dose patterns and their depth dependence.

## 2.4 Quantitative dose analysis

### 2.4.1 Minibeam profile and PVDR analysis

Lateral dose profiles were extracted perpendicular to the slit direction from the calibrated two-dimensional film dose maps. To reduce pixel-level noise, each profile was averaged over a 10-pixel-wide band parallel to the slits, corresponding to approximately 0.85 mm at 300 dpi. Peak doses were defined as local maxima, and valley doses were defined as local minima between adjacent peaks.

Expected peak and valley positions were estimated from the nominal slit geometry after accounting for beam divergence, as described in Section 2.4.3. These positions served as initial references for identifying local extrema, which were visually verified and manually adjusted when necessary. Quantitative analysis included only fully resolved beamlets whose peaks and adjacent valleys were not truncated by the jaw-defined field edges or penumbra. Consequently, the number of analyzed beamlets depended on the irradiation configuration.

Beamlet width was characterized by the full width at half maximum (FWHM), defined as the distance between the two lateral positions corresponding to 50% of the individual peak dose. Center-to-center (CTC) spacing was calculated as the distance between adjacent peak positions. To characterize beamlet width relative to spatial separation, the ratio of mean FWHM to mean CTC spacing was calculated as a dimensionless metric, particularly for evaluating the effects of irradiation depth and air gap on spatial dose modulation.

Individual peak and valley doses, local PVDR, mean peak and valley doses, and average PVDR (PVDRavg) were calculated for each profile. Local PVDR was defined as:

$$\text{PVDR}_i = \text{Dpeak,}_i / \text{Dvalley,}_i$$

where $\text{Dpeak,}_i$ is the dose at the i-th peak and $\text{Dvalley,}_i$ is the mean dose of the adjacent valley or valleys associated with that peak. Average PVDR was calculated as:

$$\text{PVDRavg} = \text{mean(Dpeak)} / \text{mean(Dvalley)}$$

The local PVDR range was reported to characterize spatial variation across the irradiated field (Li et al., 2024; McGarrigle et al., 2024; Patel et al., 2026).

Peak dose, valley dose, FWHM, and CTC spacing were summarized as mean ± standard deviation (SD), where the SD represents spatial variation among the corresponding measurements within each profile rather than repeat-measurement uncertainty. All quantitative dose metrics were derived from absolute calibrated dose profiles. Profile normalization was used only for visualization where specified.

### 2.4.2 Open-Field and PDD Analysis

For open-field measurements, lateral profile agreement was evaluated relative to EBT-XD using the root-mean-square error (RMSE) within the central ±10 mm and field ±20 mm regions. The field width was defined as the distance between the left and right positions corresponding to 50% of the mean central-field dose. The 20%–80% penumbra was determined separately at each field edge using linear interpolation, and the mean of the left- and right-edge penumbra widths was reported.

For sagittal-film PDD measurements, longitudinal dose profiles were extracted from the calibrated two-dimensional dose maps along the projected beam central-axis direction. Each depth-dose curve was normalized to its respective maximum dose (Dmax). For each field size and MSC orientation, the two repeat measurements were registered and interpolated onto a common depth grid before averaging. Orientation-dependent differences (ΔPDD) were calculated by subtracting the normalized PDD of the 0° MSC orientation from that of the 90° orientation and were expressed in percentage points.

### 2.4.3 Geometric Projection and Inverse-Square Correction for the Air-Gap Analysis

Geometric projection and inverse-square dose correction were applied separately to investigate the effects of air gap on minibeam geometry and dosimetric characteristics. The MSC entrance and exit surfaces were located at distances of 657 and 757 mm from the nominal photon source, respectively.

For an air gap $\mathrm{g}$ defined as the distance between the MSC exit and the phantom surface, and a measurement depth $\mathrm{d}$ the source-to-measurement-plane distance was calculated as:

$$\mathrm{SDD(g,d)} = 757 + \mathrm{g} + \mathrm{d}$$

where all distances were expressed in millimeters. The geometric magnification relative to the MSC entrance plane was calculated as:

$$\mathrm{M(g,d)} = \mathrm{SDD(g,d)}/657$$

The nominal geometrically projected CTC spacing and slit width were calculated as:

$$\mathrm{CTC_{geom}\,(g,d)} = 6\mathrm{M(g,d)}$$

$$\mathrm{W_{geom}\,(g,d)} = 2\mathrm{M(g,d)}$$

The projected dimensions were compared with the measured CTC spacing and FWHM. Because measured FWHM incorporates additional contributions from finite source size, geometric penumbra, and lateral scatter, it was compared with, rather than directly corrected by, the projected slit width. The ratio of mean FWHM to mean CTC spacing was also evaluated to characterize beamlet broadening relative to spatial separation. Under pure geometric magnification, the nominal slit-width-to-CTC ratio remains constant at 2/6 (33.3%), providing a geometric reference for comparison with the measured ratios.

To reduce the contribution of source-to-measurement-plane distance to absolute-dose variation, the measured peak and valley doses were normalized to the reference air gap of 243 mm using inverse-square scaling:

$$\mathrm{D_{corr,243}\,(g,d)} = \mathrm{D_{meas}\,(g,d)}\,\frac{\mathrm{SDD(g,d)}}{\mathrm{SDD(243,d)}}^{2}$$

where the reference source-to-measurement-plane distance was:

$$\mathrm{SDD(243,d)} = 1000 + \mathrm{d}$$

The corresponding reference distances were 1020, 1050, and 1100 mm at D2, D5, and D10, respectively. The same correction factor was applied to the measured mean doses and their corresponding standard deviations.

This first-order correction accounted for the inverse-square dependence of absolute dose but did not account for changes in projected beamlet geometry, photon scatter, or beamlet overlap. Because the same correction factor was applied to peak and valley doses within each profile, PVDR remained unchanged by inverse-square normalization.

### 2.4.4 Detector-array comparison

Selected Sphinx Compact and MyQA SRS measurements acquired under matched irradiation conditions were compared with film-derived dose profiles to assess profile alignment, the number and positions of resolved peaks, peak and valley doses, and PVDR. Given the finite spatial sampling and sensitive volumes of the detector arrays, these metrics were used to evaluate inter-system agreement and the ability of each detector system to resolve spatial dose modulation, rather than as primary quantitative measures of minibeam dosimetric characteristics (Angelou et al., 2024; Kawata et al., 2023; Palmer et al., 2015).

# 3. Results

## 3.1 Open-field and dosimetry-system validation

Open-field measurements were performed before inserting the MSC to establish baseline dosimetric agreement among the four dosimetry systems. Figure 2A shows the lateral dose profiles measured at D5 and D10 using EBT-XD, EBT4, Sphinx Compact, and MyQA SRS for a 6 MV beam and a $4 \times 4$ $cm^2$ jaw-defined field. Relative to EBT-XD, the RMSE ranged from 0.6% to 3.4% within the central ±10 mm region and from 1.5% to 3.6% within the field ± 20 mm region across the three complementary dosimetry systems (Table 3).

The 50% field widths measured with EBT4 agreed with EBT-XD within 0.1 mm, whereas those measured with Sphinx Compact and MyQA SRS were approximately 1.4–1.6 mm larger. The 20%–80% penumbra measured with EBT4 and MyQA SRS agreed with EBT-XD within 0.3 mm, while Sphinx Compact measured broader penumbra widths by 2.3 mm at D5 and 2.8 mm at D10. These results demonstrate differences in detector response to spatial dose gradients despite relatively close overall profile agreement.

Under the reference minibeam irradiation conditions, EBT4 and EBT-XD exhibited similar lateral dose profiles at D2, D5, and D10 (Figure 2B). The mean peak-dose differences ranged from 0.4% to 3.9%, while the mean valley-dose differences were 5.5%, 0.4%, and 1.8% at D2, D5, and D10, respectively. The corresponding PVDR differences did not exceed 1.5%, supporting the use of EBT-XD for quantitative characterization of peak and valley doses. Additional film comparisons are presented in Supplementary Figure S1D.

Both Sphinx Compact and MyQA SRS resolved all 11 central minibeam peaks at D2, D5, and D10 (Figures 2B and 2D). The mean peak-dose differences between the two detector arrays did not exceed 2.8%, and the corresponding PVDR differences did not exceed 5.4%. Additional detector-array dose maps, profile comparisons, and profile-difference summaries are presented in Supplementary Figures S1E–G.

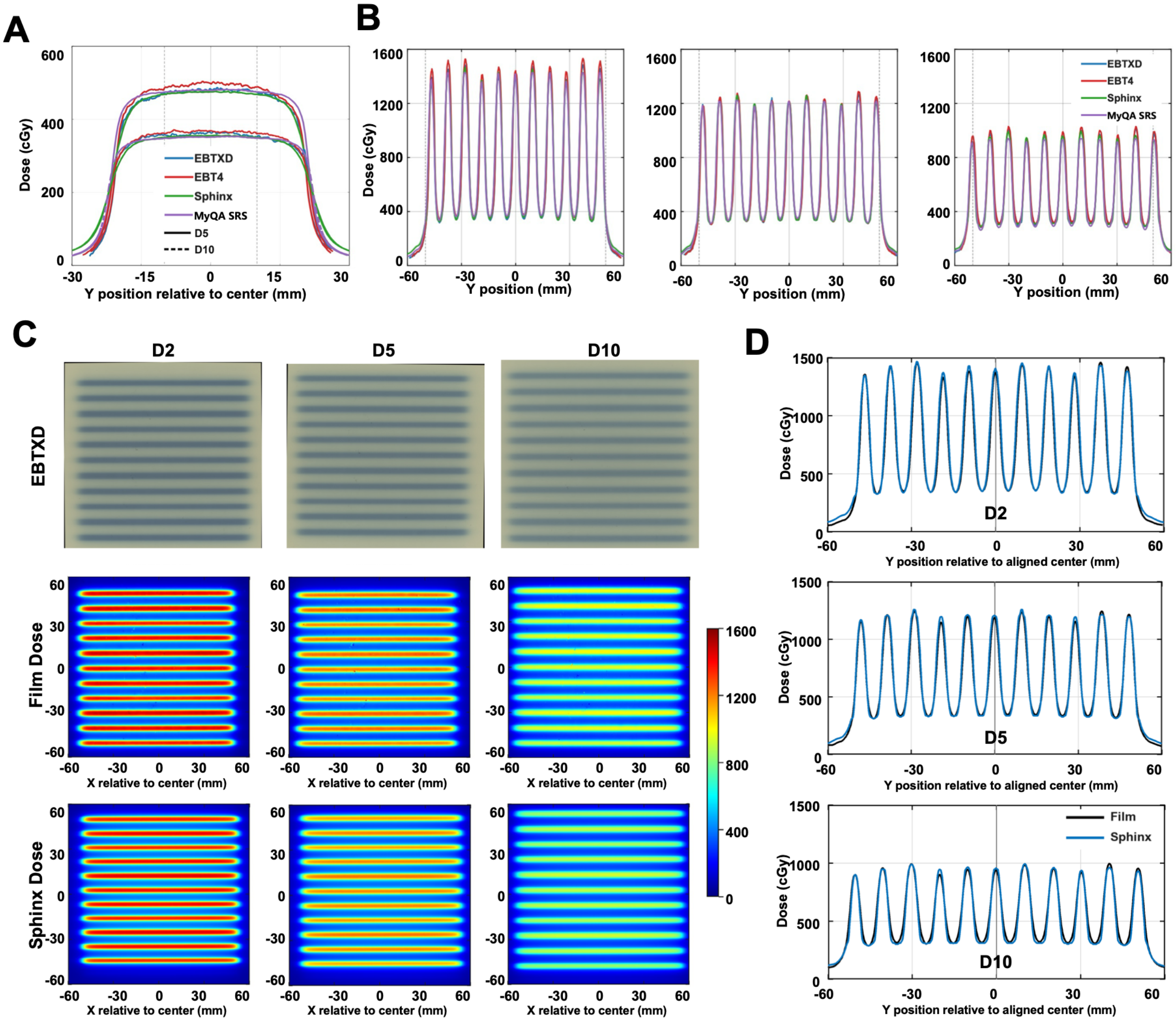

**Figure 2 Dosimetry-system comparison and photon minibeam dose distributions under reference irradiation conditions.** (A) Open-field lateral dose profiles along the Y direction at D5 and D10 measured using EBT-XD, EBT4, Sphinx Compact, and MyQA SRS for a 6 MV photon beam and a $4 \times 4$ $cm^2$ jaw-defined field. Detector-array doses were scaled from 400 to 600 MU for comparison with film measurements. (B) Minibeam lateral dose profiles measured using the four dosimetry systems at D2, D5, and D10. (C) EBT-XD film images, corresponding film-derived dose maps, and Sphinx Compact dose maps at D2, D5, and D10. (D) Corresponding center-aligned lateral dose profiles along the Y direction. All minibeam measurements in (B–D) were performed using a 6 MV photon beam, a $10 \times 10$ $cm^2$ jaw-defined field, the 0° MSC mount orientation, and a reference air gap of 243 mm.

**Table 3 Open-field profile agreement, 50% field width, and 20%–80% penumbra measured with the four dosimetry systems.**

| Depth | Dosimetry system | Center ±10 mm RMSE (%) | Field ±20 mm RMSE (%) | 50% field width (mm) | Mean 20%–80% penumbra (mm) |
|---|---|---|---|---|---|
| D5 | EBT-XD | Reference | Reference | 41.4 | 3.7 |
| | EBT4 | 3.4 | 3.2 | 41.3 | 3.6 |
| | Sphinx Compact | 1.3 | 1.5 | 42.8 | 6.0 |
| | MyQA SRS | 0.6 | 3.6 | 43.0 | 3.5 |
| D10 | EBT-XD | Reference | Reference | 43.5 | 3.8 |
| | EBT4 | 2.2 | 2.1 | 43.5 | 4.1 |
| | Sphinx Compact | 1.7 | 2.1 | 45.0 | 6.6 |
| | MyQA SRS | 2.5 | 2.3 | 45.0 | 4.0 |

**The 50% field width was defined as the distance between the left and right 50% dose positions. The 20%–80% penumbra was calculated separately at the two field edges, and the reported value is their mean.**

## 3.2 Photon minibeam spatial dose distribution under the reference conditions

Representative photon minibeam dose distributions generated by the accessory tray-mounted MSC under the reference irradiation condition (6 MV, $10 \times 10$ $cm^2$ jaw-defined field, 0° MSC mount orientation, and 243-mm air gap) are shown in Figures 2C–D. Both the two-dimensional dose maps and lateral dose profiles demonstrated regular spatially modulated dose distributions, with clearly resolved peak and valley regions at D2, D5, and D10.

Eleven fully resolved central beamlets were included in the quantitative analysis at each depth. The mean CTC spacing increased from 9.35 mm at D2 to 10.09 mm at D10, while the mean FWHM increased from 4.28 to 5.20 mm, consistent with beam divergence and depth-dependent beamlet broadening (Carver et al., 2024; Stengl et al., 2023). The corresponding FWHM-to-CTC ratio increased from 45.8% to 51.5%, indicating greater relative beamlet broadening with increasing depth.

At D2, D5, and D10, the mean peak doses were 1397.7 ± 10.9, 1199.2 ± 11.3, and 949.5 ± 5.8 cGy, respectively, while the corresponding mean valley doses were 345.1 ± 7.6, 332.4 ± 6.1, and 310.5 ± 5.2 cGy. PVDRavg decreased from 4.051 at D2 to 3.608 at D5 and 3.058 at D10, with local PVDR ranges of 3.862–4.341, 3.487–3.881, and 2.906–3.341, respectively (Table 4).

These measurements demonstrated the feasibility of generating well-resolved photon minibeam distributions using the accessory tray-mounted MSC, with spatial dose modulation maintained through the maximum investigated depth of 10 cm. This irradiation configuration served as the reference condition for subsequent investigations of configurable delivery parameters

**Table 4 Depth-dependent photon minibeam dosimetric metrics for different photon-beam configurations and field sizes.**

| Photon-beam configuration | Field size ($cm^2$) | Depth | Mean peak dose (cGy) | Mean valley dose (cGy) | $PVDR_{avg}$ | Local PVDR range |
|---|---|---|---|---|---|---|
| 6 MV | 4×4 | D2 | 1282.2 ± 24.4 | 294.8 ± 12.2 | 4.351 | 4.307–4.700 |
| | | D5 | 1096.3 ± 6.7 | 284.9 ± 1.9 | 3.849 | 3.840–4.005 |
| | | D10 | 831.8 ± 4.1 | 240.1 ± 1.2 | 3.464 | 3.435–3.627 |
| | 10×10 | D2 | 1397.7 ± 10.9 | 345.1 ± 7.6 | 4.051 | 3.862–4.341 |
| | | D5 | 1199.2 ± 11.3 | 332.4 ± 6.1 | 3.608 | 3.487–3.881 |
| | | D10 | 949.5 ± 5.8 | 310.5 ± 5.2 | 3.058 | 2.906–3.341 |
| 6 FFF | 4×4 | D2 | 1346.2 ± 1.9 | 286.0 ± 0.8 | 4.707 | 4.619–5.069 |
| | | D5 | 1115.2 ± 2.8 | 269.2 ± 2.5 | 4.142 | 4.077–4.324 |
| | | D10 | 830.2 ± 27.1 | 221.0 ± 17.6 | 3.763 | 3.655–4.024 |
| | 10×10 | D2 | 1394.5 ± 5.1 | 323.9 ± 5.8 | 4.306 | 4.208–4.531 |
| | | D5 | 1184.2 ± 5.1 | 317.0 ± 3.3 | 3.736 | 3.696–3.943 |
| | | D10 | 941.7 ± 2.3 | 298.7 ± 2.5 | 3.153 | 3.059–3.414 |

## 3.3 Field-size and MSC-mount orientation dependence of central-axis PDD

Central-axis PDD curves for the six jaw-defined field sizes and two orthogonal MSC mounting orientations are presented in Figure 3, with representative sagittal-film dose distributions shown in Figures 3A–B and quantitative PDD metrics summarized in Table 5.

Central-axis PDD exhibited modest field-size dependence for both MSC orientations. At D10, normalized PDD ranged from 58.4% to 62.6% for the 0° orientation and from 58.7% to 63.2% for the 90° orientation. Larger jaw-defined fields generally exhibited slightly higher normalized doses at D10, consistent with increased scatter contributions (Carver et al., 2024; Stengl et al., 2023).

The two orthogonal MSC mounting orientations exhibited similar normalized depth-dose characteristics (Figures 3C–E). Among the evaluated field sizes and measurement depths of D2, D5, and D10, the largest absolute PDD difference was 2.18 percentage points at D5 for the 4 × 4 $cm^2$ field. The largest positive difference was 1.60 percentage points at D2 for the 20 × 20 $cm^2$ field. Complete sagittal-film dose maps, aligned lateral profiles, and orientation-dependent dosimetric comparisons are presented in Supplementary Figures S2–S3.

**Table 5 Central-axis PDD metrics for different field sizes and MSC-mount orientations.** Values were derived from red-channel NetOD sagittal-film central-axis PDD curves and are reported as the mean of two repeat measurements for each field size and MSC-mount orientation. Each PDD curve was normalized to its own maximum dose, Dmax. D2, D5, and D10 denote depths of 2, 5, and 10 cm from the phantom surface, respectively. ΔPDD = PDD90° − PDD0°; positive values indicate higher normalized PDD for the 90° orientation. PDD and ΔPDD values are reported

to two decimal places, with ΔPDD calculated from the unrounded mean PDD values. pp, percentage points.

| Field size ($cm^2$) | 0° PDD<br>at D2/D5/D10<br>(%Dmax) | 90° PDD<br>at D2/D5/D10<br>(%Dmax) | ΔPDD with the greatest absolute magnitude among D2/D5/D10 (pp) |
|---|---|---|---|
| 2 × 2 | 96.56 / 80.41 / 58.44 | 96.31 / 80.06 / 58.74 | -0.35 at D5 |
| 4 × 4 | 97.79 / 82.72 / 60.99 | 97.24 / 80.53 / 59.95 | -2.18 at D5 |
| 8 × 8 | 96.03 / 81.73 / 60.81 | 97.57 / 82.34 / 61.44 | +1.54 at D2 |
| 10 × 10 | 96.30 / 83.03 / 62.44 | 97.01 / 82.34 / 61.84 | +0.71 at D2 |
| 15 × 15 | 96.16 / 82.00 / 62.24 | 96.56 / 83.06 / 63.21 | +1.06 at D5 |
| 20 × 20 | 95.90 / 82.29 / 62.64 | 97.50 / 83.12 / 62.72 | +1.60 at D2 |

Representative lateral dose profiles extracted from the central axis PDD dose maps for the 10 × 10 $cm^2$ field are shown in Figure 3F. Spatial dose modulation was maintained with increasing depth, although beamlet broadening and reduced peak-to-valley contrast were observed. Adjustment of the jaw-defined field size allowed the number of irradiated beamlets to be varied without changing the MSC. The numbers of analyzed dose-transmitting regions were 3, 5, 9, 11, and 17 for field sizes of 2 × 2, 4 × 4, 8 × 8, 10 × 10, and 15 × 15 $cm^2$, respectively. For the 20 × 20 $cm^2$ field, 19 dose-transmitting regions were observed, including two peripheral gaps between the outermost brass plates and the collimator frame. These peripheral regions were interpreted cautiously because of their proximity to the lateral field boundary.

These results demonstrate the flexibility of adjusting minibeam irradiation coverage through conventional jaw positioning while maintaining similar normalized depth-dose characteristics between the two MSC mounting orientations.

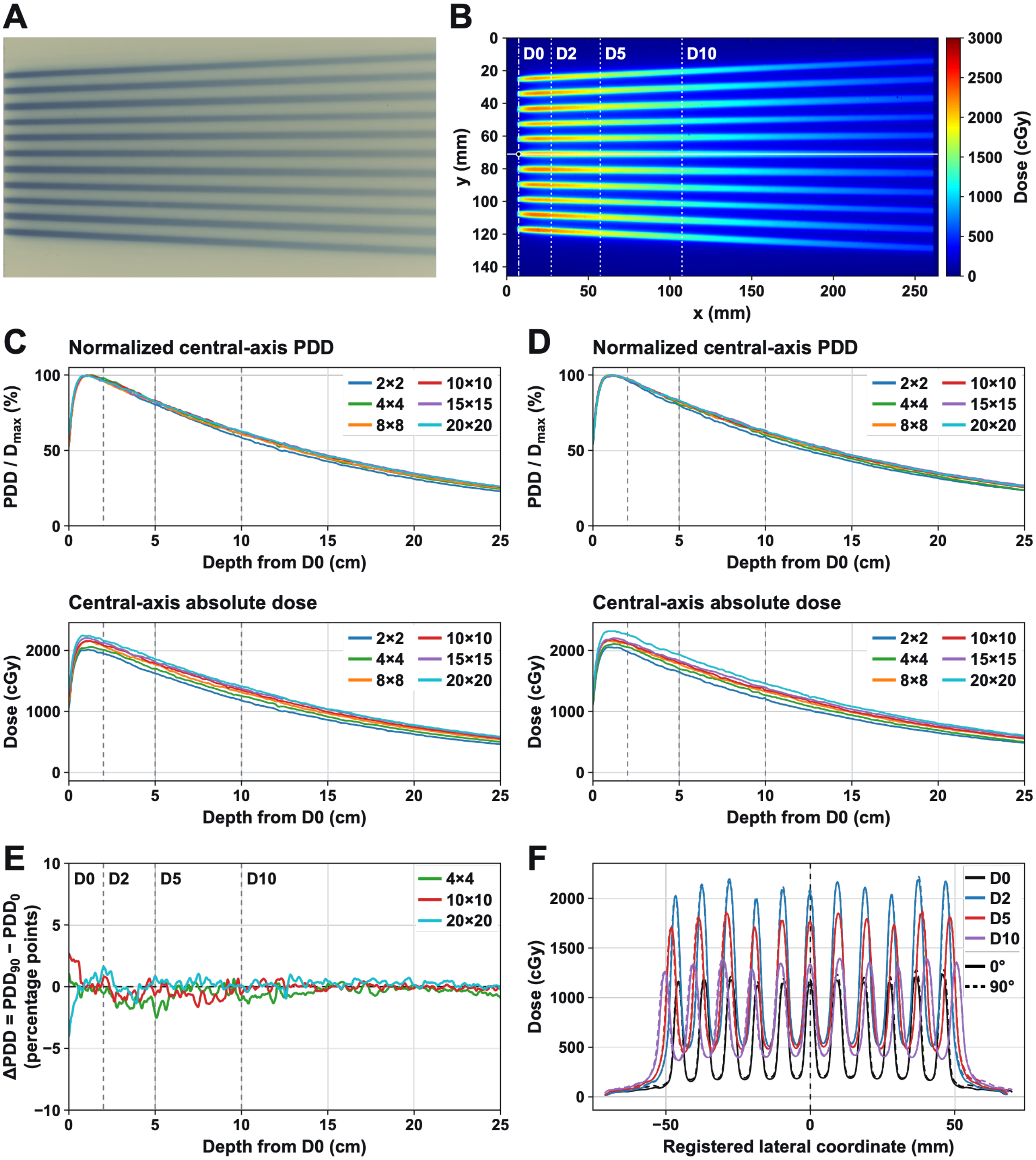

**Figure 3 Field-size and MSC mounting orientation dependence of central-axis PDD and lateral minibeam dose distributions.** (A) Representative sagittal EBT-XD film for a $10 \times 10$ $cm^2$ jaw-defined field with the MSC in the 0° mount orientation. (B) Corresponding dose map derived from red-channel NetOD analysis. (C, D) Central-axis depth-dose curves for the 0° and 90° MSC mounting orientations, respectively, showing normalized PDD (upper panels) and absolute dose in cGy (lower panels). Two repeat measurements for each field size were registered and interpolated onto a common depth grid before averaging. (E) Orientation-dependent PDD differences (ΔPDD = PDD90° − PDD0°) for selected field sizes. Dashed vertical lines indicate

D0, D2, D5, and D10. (F) Center-aligned lateral minibeam dose profiles for the $10 \times 10$ $cm^2$ field at D0, D2, D5, and D10. Colors indicate measurement depth, while solid and dashed lines represent the 0° and 90° MSC mounting orientations, respectively. The registered profile center corresponds to $x = 0$ mm.

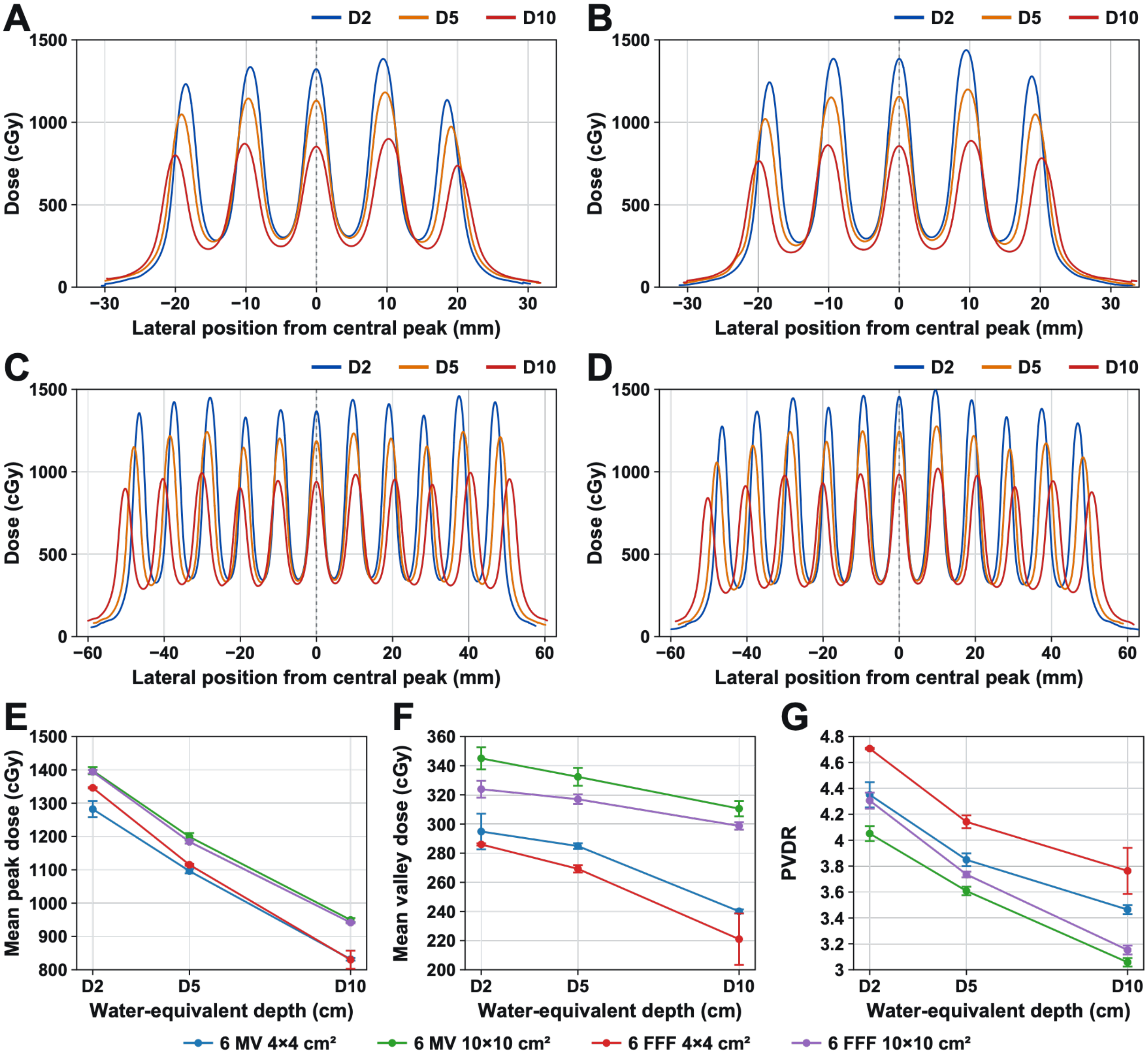

**Figure 4 Effects of photon beam configuration, jaw-defined field size, and irradiation depth on minibeam dosimetric characteristics.** (A–D) Center-aligned lateral dose profiles at D2, D5, and D10 for (A) 6 MV, $4 \times 4$ $cm^2$; (B) 6 FFF, $4 \times 4$ $cm^2$; (C) 6 MV, $10 \times 10$ $cm^2$; and (D) 6 FFF, $10 \times 10$ $cm^2$ irradiation configurations. (E) Mean peak dose, (F) mean valley dose, and (G) average peak-to-valley dose ratio (PVDRavg) as functions of water-equivalent depth for the four irradiation configurations. All measurements were performed using EBT-XD film with the MSC in the 0° mount orientation and a reference air gap of 243 mm. Dose distributions were derived from red-channel NetOD analysis.

## 3.4 Depth-Dependent Peak, Valley, and PVDR Characteristics for Different Photon-Beam Configurations and Field Sizes

Lateral film measurements were performed at D2, D5, and D10 to quantify peak dose, valley dose, and PVDR for different photon-beam configurations and field sizes. Measurements used 6 MV and 6 FFF beams with $4 \times 4$ $cm^2$ and $10 \times 10$ $cm^2$ nominal jaw-defined fields.

Because the 6 FFF beam has a nonuniform off-axis fluence distribution, the analysis did not rely on a single peak or valley. For each profile, mean peak and valley doses were calculated across all fully visible beamlets within the central analysis region. PVDRavg was calculated as the ratio of the mean peak dose to the mean valley dose, while the local PVDR range was retained to characterize position-dependent variation across the field. The same analysis region and calculation procedure were applied to the 6 MV and 6 FFF profiles.

Representative lateral profiles for the $4 \times 4$ $cm^2$ field are shown in Figures 4A–B. For both 6 MV and 6 FFF beams, the minibeam pattern remained resolvable at D2, D5, and D10. From D2 to D10, the mean peak dose decreased from $1282.2 \pm 24.4$ to $831.8 \pm 4.1$ cGy for 6 MV and from $1346.2 \pm 1.9$ to $830.2 \pm 27.1$ cGy for 6 FFF. The mean valley dose decreased from $294.8 \pm 12.2$ to $240.1 \pm 1.2$ cGy for 6 MV and from $286.0 \pm 0.8$ to $221.0 \pm 17.6$ cGy for 6 FFF. $PVDR_{avg}$ therefore decreased from 4.351 to 3.464 for 6 MV and from 4.707 to 3.763 for 6 FFF.

The $10 \times 10$ $cm^2$ field showed a similar depth-dependent decrease in spatial modulation (Figures 4C–D). At each matched beam configuration and depth, the $10 \times 10$ $cm^2$ field generally produced higher mean peak and valley doses than the $4 \times 4$ $cm^2$ field but lower $PVDR_{avg}$. $PVDR_{avg}$ decreased from 4.051 at D2 to 3.058 at D10 for 6 MV and from 4.306 to 3.153 for 6 FFF (Table 4).

Compared with 6 MV, 6 FFF produced lower mean valley doses at every matched field size and depth. The mean peak dose was higher for 6 FFF in the $4 \times 4$ $cm^2$ field at D2 and D5, comparable at D10, and slightly lower than 6 MV in the $10 \times 10$ $cm^2$ field. $PVDR_{avg}$ was higher for 6 FFF in all matched comparisons, with a maximum absolute difference of 0.356 between 6 FFF and 6 MV at D2 for the $4 \times 4$ $cm^2$ field.

Beam-configuration- and field-size-dependent trends are summarized in Figures 4E–G and Table 4, with the corresponding quantitative metrics reported at D2, D5, and D10.

## 3.5 Dependence of Photon Minibeam Geometry and Dose Characteristics on Air Gap

The dependence on air gap was evaluated by varying the air gap from 50 to 300 mm. Measurements used a 6 MV beam, a $10 \times 10$ $cm^2$ nominal jaw-defined field, and the 0° MSC-mount orientation. Geometrically projected beamlet dimensions and inverse-square-corrected doses were calculated as described in Section 2.4.3, using the default 243-mm air gap as the reference geometry.

Projected CTC spacing and slit width were calculated relative to the upstream collimator surface. Corrected doses were normalized to the source-to-measurement-plane distance corresponding to the default 243-mm air gap. PVDR was unchanged by inverse-square normalization.

**Table 6 Air-gap dependence of photon minibeam geometry and dosimetric metrics. (A) Measured and geometrically projected beamlet dimensions and PVDR. (B) Measured peak and valley doses and the corresponding doses after inverse-square normalization to the default 243-mm air-gap geometry.**

Table 6 A

| Air-gap (mm) | Depth (cm) | Measured CTC spacing (mm) | Projected CTC spacing (mm) | Measured FWHM (mm) | Projected slit width (mm) | $PVDR_{avg}$ |
|---|---|---|---|---|---|---|
| 50 | D2 | 7.59 ± 0.11 | 7.55 | 3.75 ± 0.20 | 2.52 | 3.40 |
| 50 | D5 | 7.86 ± 0.14 | 7.83 | 4.00 ± 0.22 | 2.61 | 3.12 |
| 50 | D10 | 8.33 ± 0.14 | 8.28 | 4.34 ± 0.23 | 2.76 | 2.94 |
| 100 | D2 | 8.02 ± 0.12 | 8.01 | 3.88 ± 0.21 | 2.67 | 3.55 |
| 100 | D5 | 8.27 ± 0.13 | 8.28 | 4.10 ± 0.22 | 2.76 | 3.28 |
| 100 | D10 | 8.75 ± 0.16 | 8.74 | 4.46 ± 0.23 | 2.91 | 3.03 |
| 200 | D2 | 8.96 ± 0.15 | 8.92 | 4.16 ± 0.23 | 2.97 | 3.93 |
| 200 | D5 | 9.22 ± 0.15 | 9.20 | 4.40 ± 0.24 | 3.07 | 3.54 |
| 200 | D10 | 9.68 ± 0.15 | 9.65 | 4.82 ± 0.26 | 3.22 | 3.16 |
| 300 | D2 | 9.94 ± 0.15 | 9.84 | 4.50 ± 0.26 | 3.28 | 4.22 |
| 300 | D5 | 10.21 ± 0.15 | 10.11 | 4.77 ± 0.26 | 3.37 | 3.74 |
| 300 | D10 | 10.66 ± 0.18 | 10.57 | 5.16 ± 0.28 | 3.52 | 3.36 |

Table 6 B

| Air-gap (mm) | Depth (cm) | Measured peak dose (cGy) | Correction factor | Corrected peak dose (cGy) | Measured valley dose (cGy) | Corrected valley dose (cGy) |
|---|---|---|---|---|---|---|
| 50 | D2 | 2094.6 ± 66.1 | 0.6574 | 1376.9 ± 43.5 | 616.6 ± 17.7 | 405.3 ± 11.6 |
| 50 | D5 | 1727.0 ± 52.8 | 0.6662 | 1150.5 ± 35.2 | 553.2 ± 20.0 | 368.5 ± 13.3 |
| 50 | D10 | 1237.2 ± 41.4 | 0.6799 | 841.1 ± 28.1 | 421.5 ± 14.0 | 286.6 ± 9.5 |
| 100 | D2 | 1874.8 ± 67.4 | 0.7393 | 1386.0 ± 49.8 | 528.7 ± 18.3 | 390.8 ± 13.5 |
| 100 | D5 | 1539.3 ± 46.7 | 0.7462 | 1148.6 ± 34.8 | 469.1 ± 13.9 | 350.0 ± 10.4 |
| 100 | D10 | 1126.1 ± 38.6 | 0.7569 | 852.3 ± 29.2 | 371.6 ± 14.1 | 281.3 ± 10.7 |
| 200 | D2 | 1507.3 ± 48.9 | 0.9175 | 1382.9 ± 44.9 | 383.7 ± 10.1 | 352.0 ± 9.3 |
| 200 | D5 | 1271.4 ± 39.7 | 0.9198 | 1169.4 ± 36.5 | 359.3 ± 11.5 | 330.5 ± 10.6 |
| 200 | D10 | 944.7 ± 31.3 | 0.9233 | 872.3 ± 28.9 | 299.4 ± 13.4 | 276.4 ± 12.4 |
| 300 | D2 | 1240.7 ± 41.9 | 1.1149 | 1383.2 ± 46.7 | 293.7 ± 10.0 | 327.4 ± 11.1 |
| 300 | D5 | 1060.8 ± 37.2 | 1.1115 | 1179.1 ± 41.3 | 283.7 ± 8.8 | 315.3 ± 9.8 |
| 300 | D10 | 794.5 ± 25.2 | 1.1063 | 879.0 ± 27.9 | 236.2 ± 8.6 | 261.3 ± 9.5 |

Representative D2 dose maps for each air-gap setting are shown in Figure 5A. Increasing the air gap changed the projected minibeam geometry at the measurement plane. From 50 to 300 mm, the D2 center-to-center spacing increased from 7.59 ± 0.11 to 9.94 ± 0.15 mm, and the D2 FWHM increased from 3.75 ± 0.20 to 4.50 ± 0.26 mm (Table 6). These increases primarily reflected geometric magnification of the divergent photon beam rather than changes in the physical collimator geometry.

At D2, the corresponding geometrically projected CTC spacing increased from 7.55 to 9.84 mm. Across all air gaps and depths, the measured and projected CTC values differed by no more than 0.10 mm, indicating that the observed change in CTC spacing was predominantly explained by geometric divergence.

The measured FWHM was consistently greater than the geometrically projected slit width. At D2, the projected slit width increased from 2.52 to 3.28 mm as the air gap increased from 50 to 300 mm, whereas the measured FWHM increased from 3.75 to 4.50 mm. The additional broadening was consistent with contributions from source size, geometric penumbra, and in-phantom lateral scatter. The complete depth- and air-gap-dependent film dose-map series for the 6 MV, $10 \times 10$ $cm^2$ C0 irradiation is provided in Supplementary Figure S4.

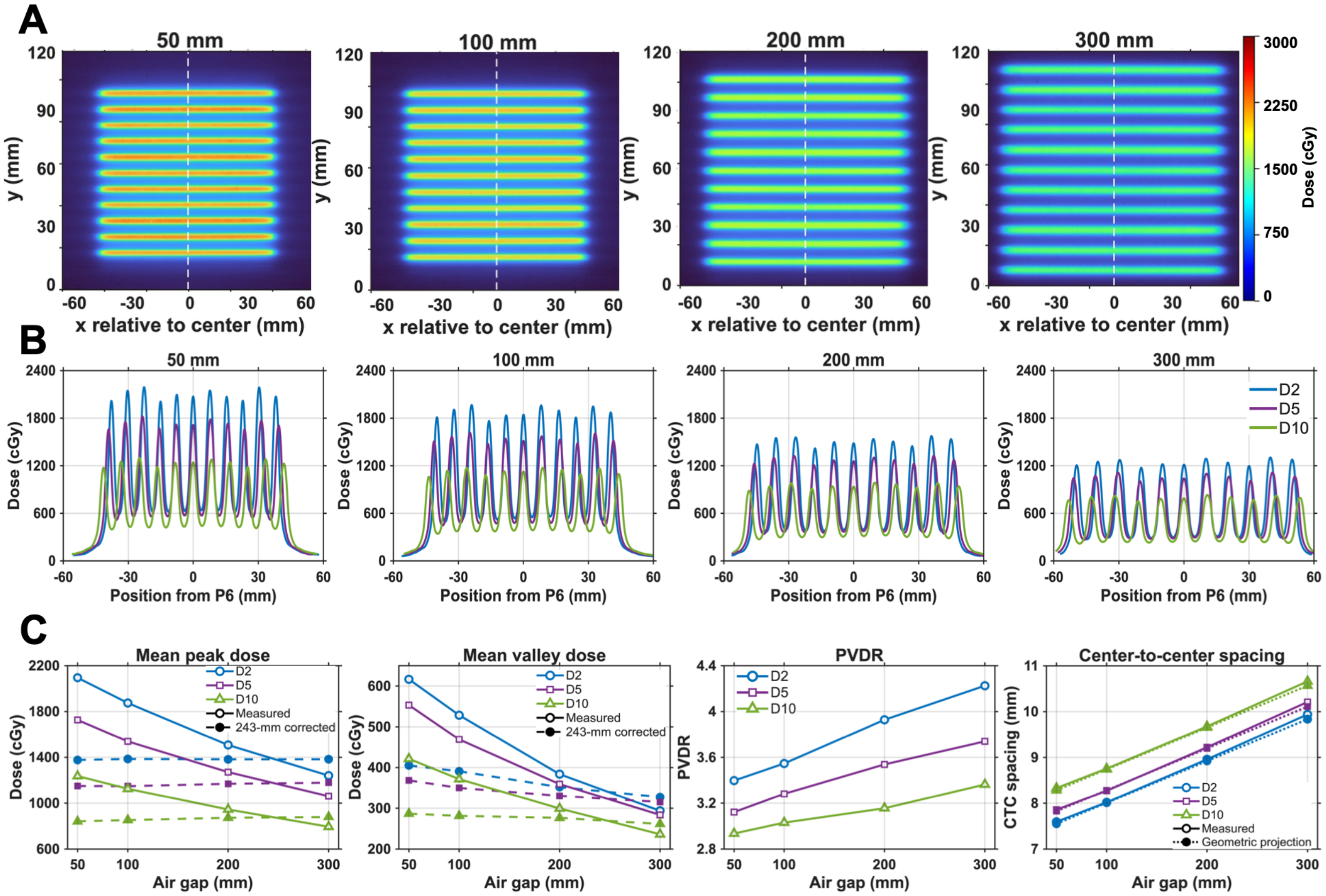

**Figure 5 Photon minibeam geometry and dose characteristics as functions of collimator-exit-to-phantom-surface distance.** Measurements were performed with a 6 MV beam, $10 \times 10$ $cm^2$ field, and 0° MSC-mount orientation. (A) D2 dose maps at collimator-exit-to-phantom-surface distances of 50, 100, 200, and 300 mm. (B) Center-aligned absolute-dose profiles with D2, D5, and D10 overlaid. (C) Measured and geometrically projected beamlet dimensions, inverse-square-corrected mean peak and valley doses, and $PVDR_{avg}$ as functions of collimator-exit-to-phantom-surface distance.

Depth-dependent profiles are shown in Figure 5B. Minibeam modulation remained visible through D10 for all air gaps, but modulation depended on both air gap and depth. Because changing the air gap also changed the source-to-measurement distance and the projected field geometry, the measured peak and valley doses were normalized to the default 243-mm air-gap geometry using inverse-square scaling before absolute-dose trends were interpreted.

After inverse-square normalization, mean peak dose showed substantially less variation among the four air gaps. Corrected mean peak dose ranged from 1376.9 to 1386.0 cGy at D2, from 1148.6 to 1179.1 cGy at D5, and from 841.1 to 879.0 cGy at D10. This convergence indicates that most of the air-gap-associated variation in uncorrected peak dose was attributable to the change in source-to-measurement distance.

In contrast, the corrected mean valley dose continued to decrease with increasing air gap. It decreased from 405.3 to 327.4 cGy at D2, from 368.5 to 315.3 cGy at D5, and from 286.6 to 261.3 cGy at D10 as the air gap increased from 50 to 300 mm. Thus, the residual valley-dose differences were not explained by inverse-square scaling alone. However, these differences still included the effects of divergence-driven changes in beamlet width and spacing, scatter, and beamlet overlap and therefore were not interpreted as an isolated air-transport effect.

Figure 5C and Table 6 summarize the measured and projected beamlet geometry, inverse-square-corrected doses, and $PVDR_{avg}$. $PVDR_{avg}$ increased with air gap at each matched depth. At D2, $PVDR_{avg}$ increased from 3.40 at 50 mm to 4.22 at 300 mm. At D5, it increased from 3.12 to 3.74, and at D10, it increased from 2.94 at 50 mm to 3.36 at 300 mm. At every air-gap setting, $PVDR_{avg}$ decreased with increasing measurement depth. Because inverse-square normalization applies the same multiplicative factor to peak and valley doses within each profile, the corresponding PVDR values were unchanged by the correction.

The observed air-gap dependence reflected the combined effects of geometric beam divergence, projected beamlet width and spacing, and scatter contribution to the valley regions. Consequently, the changes in PVDR cannot be interpreted independently of the accompanying divergence-driven changes in the projected minibeam geometry (McGarrigle et al., 2024; Stengl et al., 2023). Among the tested settings, the 300-mm air gap produced the highest $PVDR_{avg}$ at each matched depth; however, the 243-mm default geometry corresponded to the installed reference geometry and was retained for the other measurements.

### 3.6 Collimator-rotated lattice composite minibeam dose distributions

To explore the potential of a slit-based minibeam collimator for generating lattice-like dose patterns, composite irradiations were produced by sequentially rotating the clinical linac collimator while the minibeam collimator remained in the 0° mount orientation. Superimposing slit-generated minibeam fields at multiple angles extends the predominantly unidirectional pattern of a single irradiation into a multidirectional spatial dose distribution. The tested lattice composite configurations were LC30, LC60, LC90, and LC30/60, as defined in the Methods. Each component field delivered 1000 MU to the same film, yielding a composite dose distribution. Because LC30/60 comprised three component fields, whereas LC30, LC60, and LC90 each comprised two, its total delivered MU was higher; comparisons of absolute dose among configurations were therefore considered descriptive.

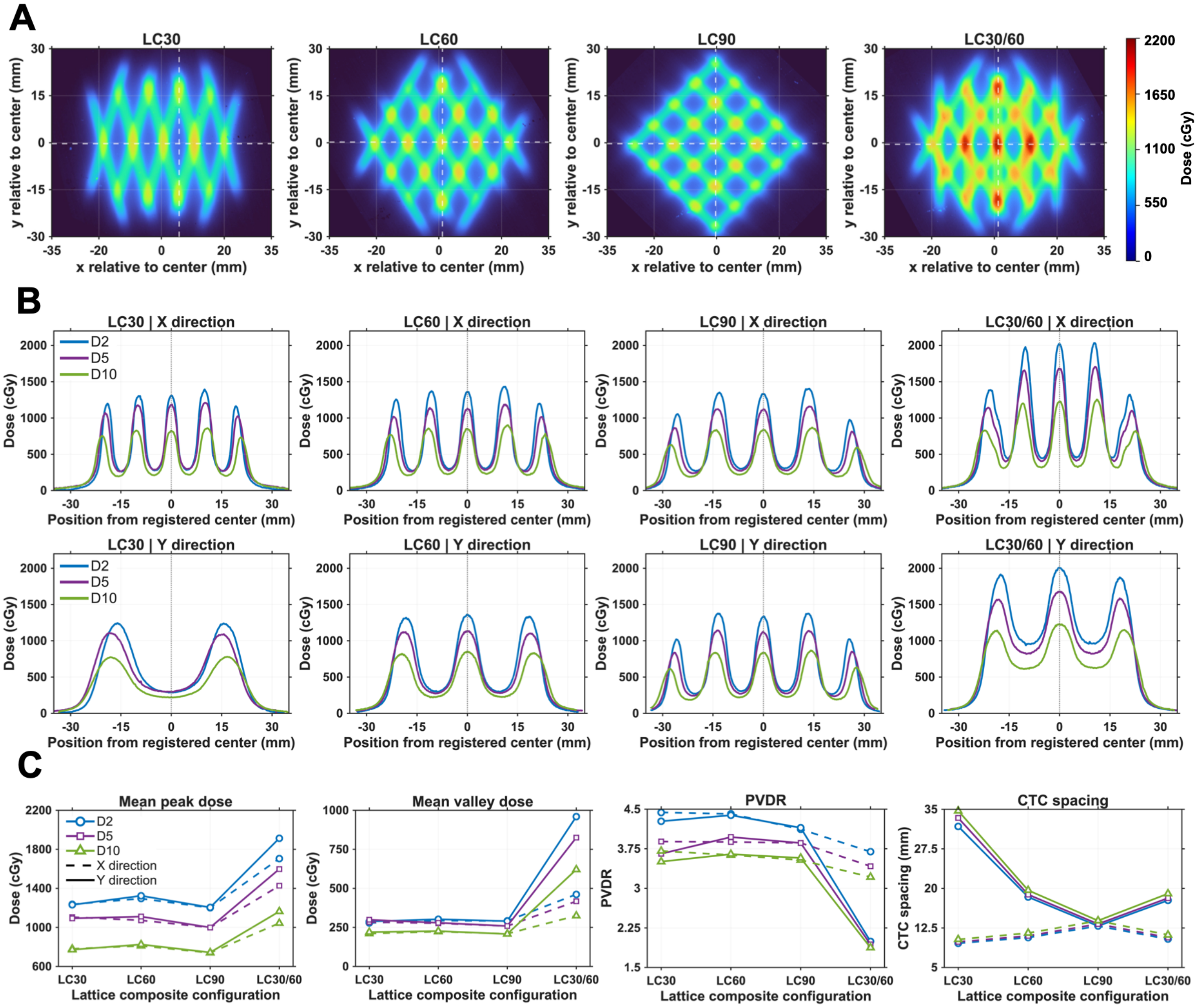

**Figure 6 Collimator-rotated lattice composite minibeam dose characteristics.** The minibeam collimator remained in the 0° mount orientation while the linac collimator was rotated to generate LC30, LC60, LC90, and LC30/60 composite configurations, corresponding to 0° + 30°, 0° + 60°, 0° + 90°, and 0° + 30° + 60°, respectively; each component angle delivered 1000 MU. Thus, LC30, LC60, and LC90 received 2000 MU in total, whereas LC30/60 received 3000 MU. (A) Red-channel NetOD D2 dose maps with profile locations overlaid and a common 0–2200 cGy color scale. (B) Overlaid D2, D5, and D10 profiles for each lattice composite configuration, with X profiles in the first row and Y profiles in the second row. Profiles were aligned to the central peak for odd peak counts and to the central valley for even peak counts. (C) Directional peak dose, valley dose, PVDR, and center-to-center spacing across lattice composite configurations. X-direction data are dashed and Y-direction data are solid.

Representative D2 composite dose maps are shown in Figure 6A. LC30 and LC60 generated oblique intersecting minibeam patterns with partial valley filling in the overlap regions. LC90 produced an orthogonal lattice-like distribution with dose enhancement at beamlet intersections and residual low-dose regions between crossing beamlets. LC30/60 produced a more distributed composite pattern, with greater valley filling and less pronounced directional peak-to-valley modulation, particularly along the Y direction.

Depth-dependent composite profiles at D2, D5, and D10 are shown in Figure 6B. Directional peak dose, valley dose, PVDR, and center-to-center (CTC) spacing are summarized in Figure 6C, while FWHM and the complete directional metrics are reported in Table 7. These data demonstrate delivery feasibility and describe depth- and angle-dependent dose-pattern trends rather than an optimized lattice geometry. With increasing depth, composite profiles showed reduced peak-to-valley modulation while angle-dependent spatial differences remained visible.

Detailed directional metrics are listed in Table 7. LC90 produced the most similar X- and Y-direction metrics, consistent with its orthogonal and approximately symmetric composite geometry. In contrast, LC30/60 showed greater Y-direction valley filling, with Y-direction PVDR values of 1.876–1.994 compared with X-direction values of 3.214–3.694. These findings demonstrate the feasibility of multidirectional lattice-like minibeam delivery and show that collimator-angle selection modifies the intersection geometry and directional modulation; however, the tested configurations were not intended to represent an optimized lattice geometry.

**Table 7 Directional profile metrics for collimator-rotated lattice composite minibeam fields.** Lattice composite abbreviations are defined as LC30 = 0° + 30°, LC60 = 0° + 60°, LC90 = 0° + 90°, and LC30/60 = 0° + 30° + 60°. Each component angle delivered 1000 MU. Values are reported as mean ± standard deviation where a dispersion estimate was available; values without an uncertainty term are reported as single values. CTC, center-to-center spacing. Because LC30/60 received 3000 MU whereas LC30, LC60, and LC90 each received 2000 MU, absolute peak- and valley-dose comparisons among configurations are descriptive and were not used to rank the configurations.

| Configuration–direction | Depth (cm) | Peak dose (cGy) | Valley dose (cGy) | PVDR | FWHM (mm) | CTC (mm) |
|---|---|---|---|---|---|---|
| LC30-X | D2 | 1236.7 ± 100.2 | 278.6 ± 10.8 | 4.438 | 3.59 ± 0.35 | 9.59 ± 0.24 |
| LC30-Y | D2 | 1231.4 ± 2.4 | 288.3 | 4.272 | 9.68 ± 0.13 | 31.75 |
| LC30-X | D5 | 1105.4 ± 89.2 | 284.4 ± 15.8 | 3.887 | 3.70 ± 0.37 | 9.86 ± 0.22 |
| LC30-Y | D5 | 1092.7 ± 13.3 | 298.9 | 3.656 | 9.96 ± 0.16 | 33.36 |
| LC30-X | D10 | 780.9 ± 58.8 | 210.6 ± 10.2 | 3.708 | 3.91 ± 0.41 | 10.33 ± 0.27 |
| LC30-Y | D10 | 771.8 ± 5.0 | 220.1 | 3.507 | 10.50 ± 0.08 | 34.71 |
| LC60-X | D2 | 1295.5 ± 100.8 | 293.7 ± 16.2 | 4.411 | 4.05 ± 0.35 | 10.69 ± 0.24 |
| LC60-Y | D2 | 1324.1 ± 21.2 | 301.9 ± 0.5 | 4.386 | 6.85 ± 0.15 | 18.37 ± 0.00 |
| LC60-X | D5 | 1072.6 ± 80.9 | 276.5 ± 11.8 | 3.879 | 4.24 ± 0.36 | 11.01 ± 0.22 |
| LC60-Y | D5 | 1110.9 ± 16.5 | 279.7 ± 3.5 | 3.972 | 7.08 ± 0.18 | 18.84 ± 0.06 |
| LC60-X | D10 | 811.0 ± 60.9 | 223.3 ± 10.2 | 3.632 | 4.39 ± 0.38 | 11.54 ± 0.24 |
| LC60-Y | D10 | 825.2 ± 17.1 | 226.2 ± 2.7 | 3.648 | 7.42 ± 0.18 | 19.64 ± 0.12 |
| LC90-X | D2 | 1201.1 ± 203.0 | 291.5 ± 18.7 | 4.120 | 4.68 ± 0.75 | 12.87 ± 0.40 |
| LC90-Y | D2 | 1204.8 ± 194.3 | 290.5 ± 21.9 | 4.148 | 4.72 ± 0.69 | 12.87 ± 0.54 |

| Configuration–direction | Depth (cm) | Peak dose (cGy) | Valley dose (cGy) | PVDR | FWHM (mm) | CTC (mm) |
|---|---|---|---|---|---|---|
| LC90-X | D5 | 998.5 ± 170.5 | 258.6 ± 21.0 | 3.861 | 4.84 ± 0.80 | 13.25 ± 0.54 |
| LC90-Y | D5 | 999.3 ± 164.6 | 258.9 ± 19.4 | 3.859 | 4.87 ± 0.76 | 13.25 ± 0.39 |
| LC90-X | D10 | 739.5 ± 131.9 | 209.1 ± 18.5 | 3.536 | 5.11 ± 0.84 | 13.86 ± 0.57 |
| LC90-Y | D10 | 743.6 ± 125.7 | 208.0 ± 20.4 | 3.576 | 5.12 ± 0.77 | 13.89 ± 0.49 |
| LC30/60-X | D2 | 1704.9 ± 351.9 | 461.5 ± 5.8 | 3.694 | 4.46 ± 0.38 | 10.39 ± 0.14 |
| LC30/60-Y | D2 | 1913.2 ± 73.9 | 959.4 ± 6.2 | 1.994 | 6.26 ± 0.78 | 17.74 ± 0.42 |
| LC30/60-X | D5 | 1426.4 ± 301.9 | 417.1 ± 3.5 | 3.419 | 4.59 ± 0.40 | 10.69 ± 0.16 |
| LC30/60-Y | D5 | 1597.9 ± 63.6 | 824.9 ± 0.3 | 1.937 | 6.38 ± 0.84 | 18.16 ± 0.18 |
| LC30/60-X | D10 | 1043.9 ± 215.8 | 324.8 ± 7.1 | 3.214 | 4.85 ± 0.45 | 11.20 ± 0.23 |
| LC30/60-Y | D10 | 1163.7 ± 51.2 | 620.4 ± 8.7 | 1.876 | 6.65 ± 0.87 | 19.01 ± 0.18 |

## 4. Discussion

This study demonstrated the technical feasibility of enabling photon MBRT on a modern clinical linear accelerator through a practical accessory tray-mounted multi-slit collimator. The design allows straightforward installation and removal without substantial modification to the treatment unit, thereby minimizing the technical barriers associated with MBRT implementation. Comprehensive dosimetric characterization using sagittal and planar film measurements, independent film comparisons, and complementary detector-array measurements demonstrated well-resolved spatial dose modulation across a range of irradiation conditions. Importantly, the system enables flexible adjustment of minibeam geometry and dosimetric characteristics through existing linac delivery parameters, including photon beam selection, jaw positioning, couch positioning, and collimator rotation. Together, these findings establish an initial technical and dosimetric foundation for integrating photon MBRT into modern clinical radiotherapy platforms.

A key consideration in the development of the proposed system was to minimize the technical and operational barriers to clinical implementation. Previous studies have demonstrated the feasibility of generating photon minibeams using medical linear accelerators (Cranmer-Sargison et al., 2015; Stengl et al., 2023; Carver et al., 2024). The present work places particular emphasis on practical hardware integration through direct mounting of the MSC onto the existing linac accessory tray, allowing straightforward installation and removal while maintaining compatibility with conventional machine-controlled delivery parameters. The provision for accessory identification coding further offers a pathway toward integration with established machine safety mechanisms. From a clinical perspective, such an approach could facilitate the incorporation of photon MBRT into existing treatment workflows without requiring dedicated irradiation infrastructure. Although further mechanical, dosimetric, and safety commissioning is necessary, the proposed design represents an important initial step toward routine clinical implementation of photon MBRT.

Accurate characterization of steep dose gradients and low-dose valley regions is essential for the commissioning of photon MBRT systems. The high spatial resolution of radiochromic film enables detailed characterization of minibeam geometry, peak and valley doses, and PVDR, while complementary EBT4 measurements provide an independent assessment of low-dose accuracy (Miura et al., 2016; Palmer et al., 2015, 2023; Lombardi et al., 2026). Although detector arrays are subject to spatial sampling and sensitive-volume limitations (Angelou et al., 2024; Kawata et al., 2023), both Sphinx Compact and MyQA SRS resolved all 11 central beamlets under the reference irradiation conditions. From a clinical implementation perspective, these systems offer practical advantages through immediate dose readout and simplified measurement workflows. A complementary dosimetry strategy, combining high-resolution film measurements for detailed commissioning with detector-array measurements for routine verification of beamlet positioning, output consistency, and delivery reproducibility, may provide an efficient framework for future photon MBRT quality assurance. Further investigation is warranted to establish appropriate QA procedures and acceptance criteria.

Conventional jaw positioning allows adjustment of minibeam irradiation coverage without exchanging the MSC. The modest field-size dependence of central-axis PDD was likely associated with changes in scatter conditions and collimator transmission (Carver et al., 2024; Stengl et al., 2023). The two orthogonal MSC mounting orientations exhibited similar normalized PDD characteristics, with a maximum difference of 2.18 percentage points. Although spatial dose modulation was maintained through 10 cm depth, beamlet broadening and increased relative valley-dose contribution reduced peak-to-valley contrast (Carver et al., 2024; McGarrigle et al., 2024). The peripheral dose transmission observed with the $20 \times 20$ $cm^2$ field warrants consideration when establishing permissible jaw openings during clinical commissioning.

The decrease in PVDR with increasing depth is consistent with lateral scatter and beamlet broadening, resulting in a greater relative valley-dose contribution (Carver et al., 2024; Masilela and Prezado, 2023; McGarrigle et al., 2024; Stengl et al., 2023). Under matched irradiation conditions, 6 FFF consistently produced higher PVDR than 6 MV, primarily due to lower valley doses. This difference likely reflects the combined effects of photon energy spectrum, head scatter, and off-axis fluence distribution rather than flattening filter removal alone (Paynter et al., 2014). Increasing the jaw-defined field size increased both peak and valley doses, with a proportionally greater increase in valley dose resulting in lower PVDR (Carver et al., 2024; Stengl et al., 2023). These findings demonstrate that photon beam selection and field size provide additional means of adjusting spatial dose modulation.

Air gap represents an important geometric parameter influencing photon minibeam dosimetry (Carver et al., 2024; Stengl et al., 2023). Although increasing the air gap enlarged both beamlet width and CTC spacing, the FWHM-to-CTC ratio decreased, indicating that spatial separation increased proportionally faster than beamlet broadening. This trend contrasts with the increasing relative beamlet width observed with irradiation depth and may partially explain the opposite PVDR trends. Following inverse-square correction, peak doses remained relatively consistent across air gaps, whereas valley doses continued to decrease, suggesting additional contributions from changes in beamlet geometry, overlap, and scatter (McGarrigle et al., 2024; Stengl et al., 2023). These findings highlight the potential of air-gap adjustment to modify spatial dose modulation through conventional couch positioning without altering the collimator hardware.

The beamlet dimensions achieved in the present study warrant consideration in the context of existing MBRT literature. Although the nominal slit width was 2 mm, geometric divergence and beamlet broadening resulted in measured FWHM values of approximately 4–5 mm under the reference irradiation conditions, exceeding the beamlet widths commonly investigated in preclinical MBRT studies. However, spatial dose modulation is governed not only by beamlet width but also by beamlet spacing, peak and valley doses, and PVDR (McGarrigle et al., 2024; Prezado et al., 2024). The present study primarily addresses the technical feasibility of implementing spatially modulated photon irradiation on a modern clinical linear accelerator rather than establishing biologically optimal minibeam dimensions. Further optimization of collimator geometry and biological investigations will be necessary to determine the therapeutic implications of the achievable beamlet dimensions.

The multidirectional irradiation results further demonstrate the delivery flexibility of the accessory tray-mounted MSC. Using existing linac collimator rotation capabilities, different lattice-like dose distributions were generated without additional hardware manipulation. Crossed and interlaced beam arrangements have previously been explored to combine spatial dose modulation with improved target coverage (Dilmanian et al., 2006). Among the evaluated configurations, LC90 produced the most balanced directional dose modulation, whereas LC30/60 resulted in greater valley filling and reduced Y-direction PVDR. The ability to vary collimator angles and potentially optimize the relative weighting of individual fields introduces additional degrees of freedom for tailoring spatial dose distributions to specific therapeutic objectives. Future treatment-planning development and three-dimensional dose evaluation will be necessary to fully exploit this delivery flexibility (Li et al., 2024; Luongo et al., 2026; Patel et al., 2026).

Beyond the immediate technical feasibility demonstrated in this study, enabling photon MBRT on a modern clinical linear accelerator provides an opportunity to leverage established technologies in image guidance, precision patient positioning, advanced treatment delivery, and adaptive radiotherapy. These capabilities may be particularly valuable for MBRT, where the spatial arrangement of high- and low-dose regions introduces additional considerations for geometric accuracy, anatomical variations, and treatment optimization. The ability to incorporate photon MBRT into an established clinical radiotherapy platform provides a foundation for future development of patient-specific treatment planning, image-guided delivery, and potentially adaptive MBRT, thereby facilitating its clinical translation.

## 5 Conclusion

This study demonstrated the technical feasibility of enabling photon MBRT on a modern clinical linear accelerator through a practical accessory tray-mounted multi-slit collimator design. Comprehensive dosimetric characterization established the dependence of beamlet geometry, peak and valley doses, and PVDR on irradiation depth, photon beam configuration, field size, and air gap. The ability to generate multidirectional, lattice-like dose distributions through conventional collimator rotation further demonstrated the delivery flexibility of the system. By minimizing hardware modifications and setup complexity while leveraging existing linac delivery capabilities, the proposed system establishes an initial technical and dosimetric foundation for the clinical translation of photon MBRT. Further development in treatment planning, commissioning, and safety validation will facilitate the integration of photon MBRT with advanced clinical radiotherapy technologies.

## 6 Acknowledgments

This work was supported in part by xxx

# Supplementary Figures

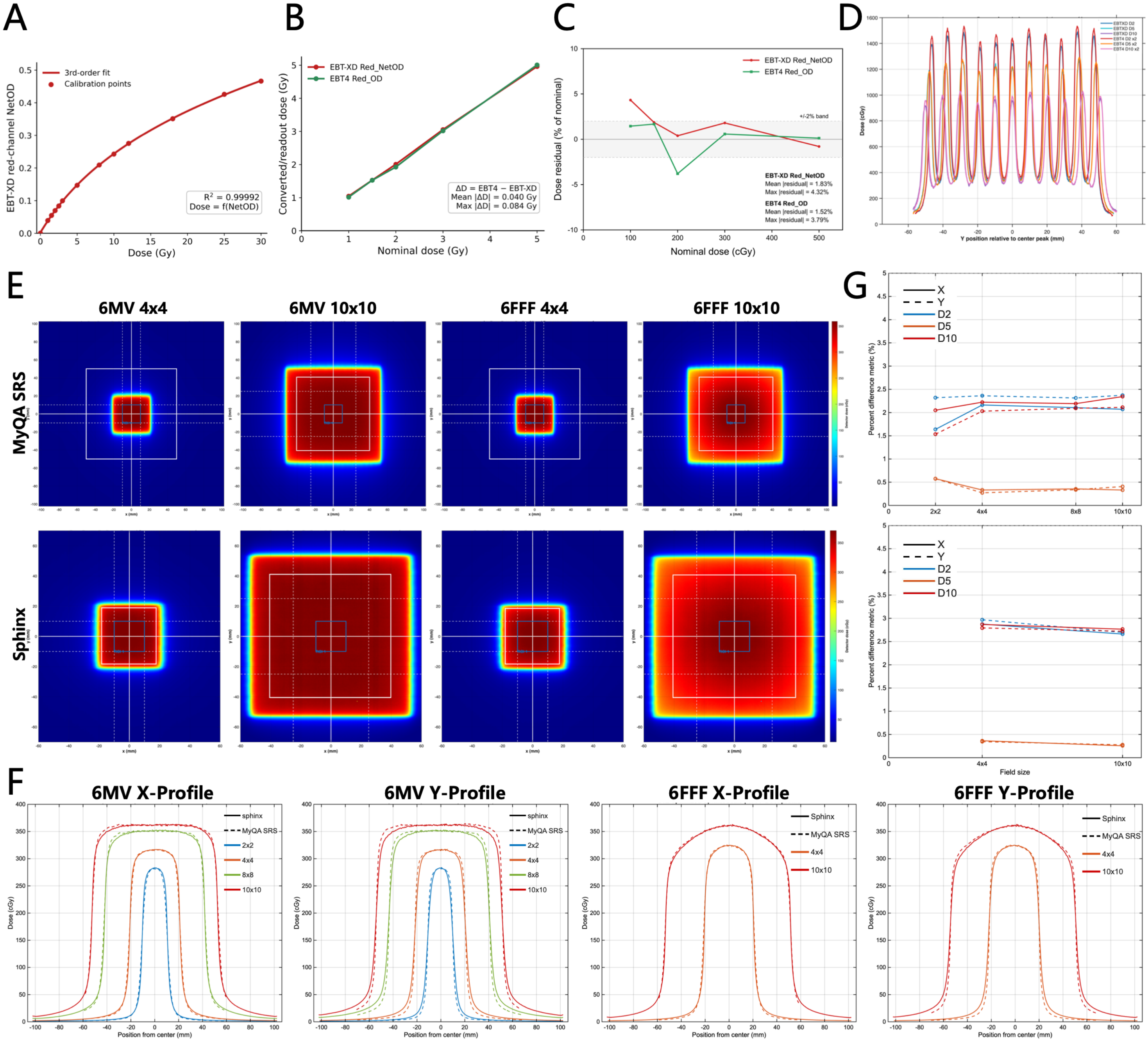

**Figure S 1 Film calibration and detector-array validation.** (A) EBT-XD red-channel NetOD calibration. (B) Low-dose EBT-XD and EBT4 calibration comparison. (C) Calibration fit residuals. (D) EBT-XD/EBT4 slit-profile validation for a $10 \times 10$ $cm^2$ field. (E) Sphinx Compact and MyQA SRS dose maps for $4 \times 4$ and $10 \times 10$ $cm^2$ fields at D5 under 6 MV and 6 FFF beams. (F) D5 profile overlays across field sizes; Sphinx Compact, solid lines; MyQA SRS, dashed lines. (G) Central 50% field-width profile differences across fields and depths.

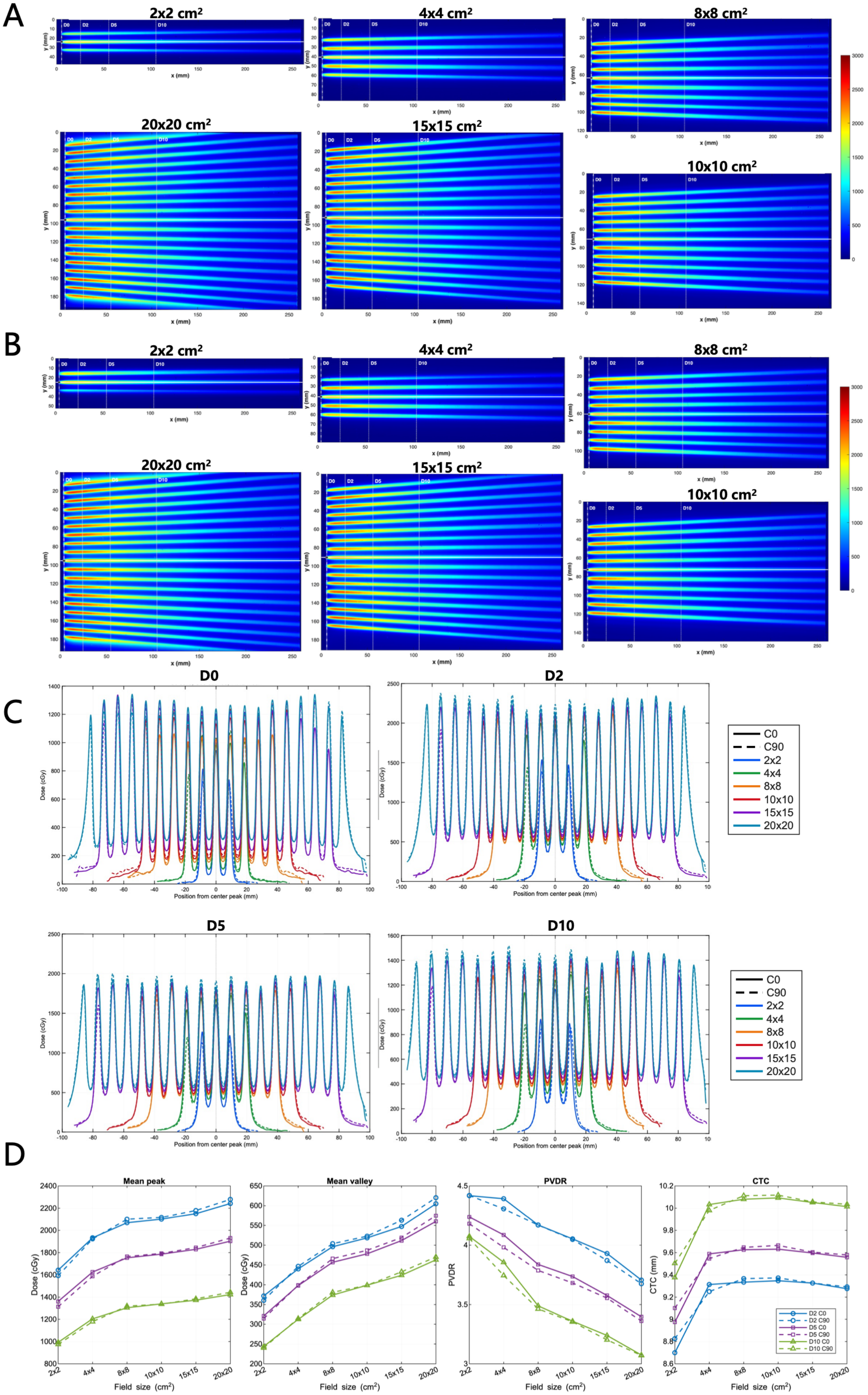

**Figure S 2 Complete sagittal-film PDD maps, aligned field-size profiles, and orientation-dependent profile metrics.** (A) Sagittal-film dose maps for the 0° MSC-mount orientation across $2 \times 2$ to $20 \times 20$ $cm^2$ fields. (B) Sagittal-film dose maps for the 90° MSC-mount orientation across the same field sizes. (C) Center-peak-aligned NetOD Red lateral dose profiles comparing 0° and 90° MSC-mount orientations across field sizes and depths. Solid lines indicate 0° orientation, and dashed lines indicate 90° orientation. (D) Field-size trends in mean peak dose, mean valley dose, PVDR, and center-to-center spacing derived from the aligned NetOD Red profiles.

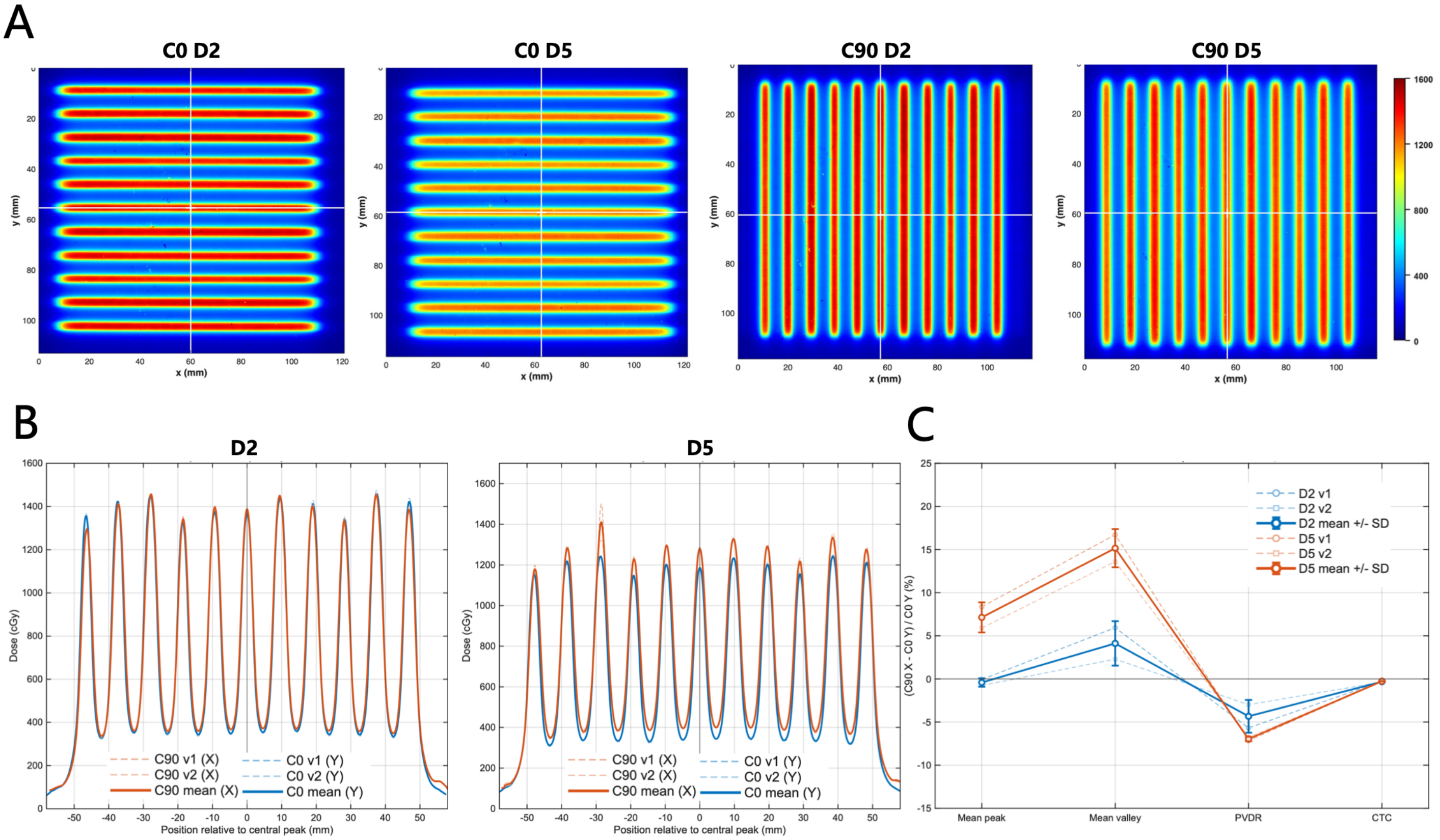

**Figure S 3 C0/C90 film dose-map and profile comparison.** (A) NetOD Red dose maps for C0 and C90 at D2 and D5. (B) Central-peak-aligned profiles comparing C0 Y and C90 X profiles. (C) C90-versus-C0 percent differences for mean peak, mean valley, PVDR, and CTC, calculated as: percent difference = (C90 X − C0 Y) / C0 Y × 100%.

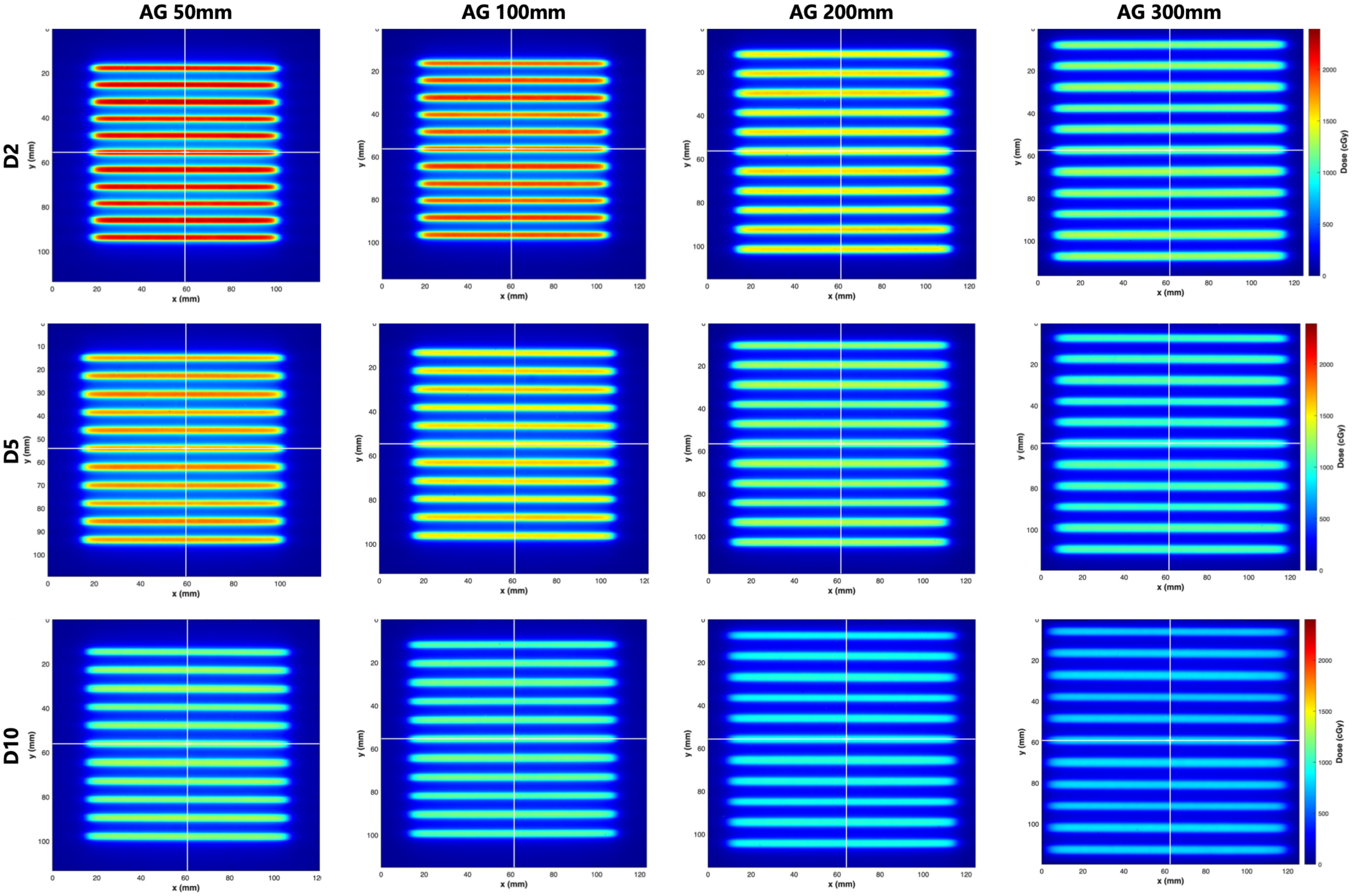

**Figure S 4 Depth- and AG-dependent NetOD Red dose maps for 6 MV, 10 × 10 $cm^2$ C0 irradiation.**